\documentclass[preprint,12pt]{elsarticle}

\usepackage{amsmath}
\usepackage{amssymb}
\usepackage{enumerate}
\usepackage{xspace}
\usepackage{placeins}
\usepackage{algorithm,algorithmic}
\usepackage{tabularx}
\usepackage{caption}
\usepackage{pgfplots, pgfplotstable, booktabs, colortbl, array}
\usepackage{multirow}
\graphicspath{{../figures/chap2/}{../figures/chap3/}{../figures/chap5.1/}{../figures/chap5.2/}{../figures/chap5.4/}}

\newcommand{\FEPL}{\textsc{FEP-L}\xspace}
\newcommand{\FIP}{\textsc{FIP}\xspace}

\newcommand{\FIPSGEFC}{\textsc{FIP-SG-EFC}\xspace}

\usepackage{float}
\floatstyle{plaintop}
\restylefloat{table}

\usepackage{todonotes}

\renewcommand{\algorithmicrequire}{\textbf{Input:}}
\renewcommand{\algorithmicensure}{\textbf{Output:}}

\DeclareMathOperator*{\argmin}{arg\,min}

\newcommand{\ignore}[1]{}

\usepackage{amsfonts}

\newcommand{\norm}[1]{\|#1\|}



\journal{Computer Physics Communications}

\usepackage[hidelinks]{hyperref}
\usepackage{cleveref}

\begin{document}

\begin{frontmatter}



\title{Numerical simulations of CCP-2D GEC with sGMRES}


\author[addr1,addr2]{Zhenyu Zou}
\author[addr1]{Haoran Guan}
\author[addr1]{Kangxin Liu\corref{cor1}}\ead{liukangxin3@huawei.com}
\author[addr1]{Yufeng Wei\corref{cor1}}\ead{wei.yufeng@huawei.com}
\author[addr1]{Yipei Chen}
\author[addr1]{Peiting You}
\author[addr1]{Yuwei Fan}

\cortext[cor1]{Corresponding authors.}

\address[addr1]{Theory Lab, Huawei Leibniz Research Center, Sha Tin, New Territories, 999077, Hong Kong SAR, China}
\address[addr2]{Department of Mechanical and Automation Engineering, The Chinese University of Hong Kong, Sha Tin, New Territories, 999077, Hong Kong SAR, China}
 
\begin{abstract}
Fluid simulations of capacitively coupled plasmas (CCP) require the advancement of many radio-frequency (RF) cycles, making both the discretization scheme and the linear solver important to the computational efficiency. This work develops a finite-volume framework for the 2D axisymmetric Gaseous Electronics Conference (GEC) reference cell on a structured, nonuniform cylindrical mesh. Both the explicit and the implicit schemes using the conventional drift-diffusion fluxes are compared with an implicit scheme incorporating the Scharfetter-Gummel (SG) discretization and an electron-energy flux correction. The resulting sparse linear systems are solved using the incomplete LU-preconditioned sketched GMRES (ILU-sGMRES). To the best of our knowledge, this is the first application of the randomized solver to the 2D axisymmetric GEC capacitively coupled plasma fluid simulations. The tests of the temporal resolution show that, at $150$ steps per RF cycle, the numerical schemes, \FIP and \FIPSGEFC, yield maximum relative differences in the final-cycle-averaged fields of $1.285\%$ and $1.043\%$, respectively, compared with their corresponding results with $600$ steps per RF cycle as the reference. Relative to ILU-GMRES, ILU-sGMRES reduces the end-to-end wall-clock time by up to $25.38\%$ in the single-machine benchmark and $15.07\%$ in the cluster benchmark. In a separate field comparison, the maximum relative difference between the two iterative solvers is only $0.194\%$. Tests over $27$ voltage-pressure-frequency (v-p-f) combinations assess the persistence of the discharge, periodic convergence and the computational completion further. These results support the use of the implicit SG discretization and ILU-sGMRES for the efficient multidimensional plasma fluid simulations.
\end{abstract}

\begin{keyword}
Capacitively coupled plasma \sep Scharfetter-Gummel flux \sep Semi-implicit scheme \sep Numerical methods
\end{keyword}

\end{frontmatter}



\section{Introduction}
Radio-frequency (RF) capacitively coupled plasmas (CCP) are widely used in semiconductor manufacturing for the etching, thin-film deposition and the surface modification \cite{AlvesMarques2012,Bi2011}. Their sheath dynamics, electron heating, power deposition  and spatial uniformity depend on the operating conditions, driving waveforms and the reactor geometry \cite{Belenguer1990,ChenRaja2004,Bi2011,Zhang2012a,Zhang2012b} strongly. The Gaseous Electronics Conference (GEC) reference cell provides a well-defined configuration for studying and comparing the plasma models \cite{BoeufPitchford1995,DeChant2023,Sitaraman2025}. Compared with the 1D parallel-plate models, an axisymmetric GEC model resolves the radial and the axial variations, electrode-edge effects and the particle transport into the surrounding chamber \cite{Lymberopoulos1994,BoeufPitchford1995}, providing a representative setting for studying the numerical methods for the multidimensional plasma fluid simulations.

Fluid models couple the continuity equations of the charged species, an electron energy equation and the Poisson's equation to describe the macroscopic plasma behavior at a lower computational cost than the kinetic models \cite{Boeuf1987,GogolidesSawin1992,AlvesMarques2012}. Nevertheless, fluid simulations of CCP-2D remain computationally demanding. Steep sheath gradients require locally refined meshes, while the disparate particle time scales and the coupling among the transport, electron energy and the electric field complicate the time integration \cite{Lymberopoulos1994,Teunissen2020,Sitaraman2025}. Simulations often require many RF cycles to approach a periodic state, so the temporal resolution required by the discretization and the cost of the linear solver at each step determine the overall computational efficiency jointly. Improving these two aspects reduces the cost of the individual simulations and supports broader comparisons of the operating conditions and the parameter studies.

Several numerical schemes and solution methods have been developed to address these numerical difficulties. Hammond compared the flux discretizations, time-integration methods and the computational costs for RF discharge simulations, demonstrating the resulting methods in a 2D GEC geometry \cite{Hammond2002}. However, their main scheme and the comparisons of the time step used the 1D cases for testing. Hung investigated the implicit solution methods, preconditioning and the parallel performance for the discharges of the 2D GEC \cite{Hung2011}. Recent strategies for the fast fluid simulations of CCP \cite{LiWang2025}, implicit coupled methods with the adaptive meshes \cite{ArslanbekovKolobov2021}, plasma fluid frameworks such as SOMAFOAM and Zapdos \cite{VermaVenkattraman2021,DeChant2023} and the GPU-accelerated implementations such as Vidyut3d \cite{Sitaraman2025} have extended the capabilities of the multidimensional plasma simulations further. These developments improve the efficiency through the discretization, time integration and the computational implementation. Implicit schemes relax the restrictions of the times step of the explicit advancement but require the solution of linear systems at each step. Once the time-step sensitivity and the field results of an implicit scheme have been assessed, reducing the cost of the linear solver provides a further route to improving the overall computational efficiency.

For the model of CCP-2D, the implicit discretization produces sparse and nonsymmetric linear systems that must be solved repeatedly. Preconditioned generalized minimal residual (GMRES) methods are widely used for such systems, but the costs of the standard Arnoldi orthogonalization and the storage of the basis increase with the dimension of the Krylov subspace. A larger dimension of the restart retains more information of the subspace while increasing the cost per iteration. A recent variant of GMRES, the sketched GMRES (sGMRES), combines the truncated orthogonalization with a randomized projection to reduce this cost \cite{nakatsukasa2024}. Whether the lower cost of the basis contruction translates into shorter simulation times of CCP also depends on the iteration count and the fraction of the overall cost spent on linear solves. Differences in the computed solutions also propagate through the subsequent plasma time advancement. Therefore, it is necessary to establish whether sGMRES produces the plasma fields close to those obtained with GMRES in the simulations of CCP-2D GEC, how much it reduces the overall runtime and how the dimension of the restart affects this benefit. These questions connect the computational properties of the randomized Krylov methods with the practical requirements of the plasma simulations.

This work develops a framework of the fluid simulation of CCP-2D GEC on a structured, nonuniform cylindrical mesh and compares three numerical schemes: an explicit conventional drift-diffusion scheme (\FEPL), an implicit conventional drift-diffusion scheme (\FIP) and an implicit Scharfetter–Gummel scheme with a correction of the flux for the electron energy (\FIPSGEFC). We compare the temporal resolution, plasma fields and the computational costs to establish the numerical performance of these schemes. For the selected implicit scheme, we introduce the incomplete LU (ILU)-preconditioned sGMRES, comparing with ILU-GMRES and the direct SparseLU. To the best of our knowledge, this is the first application of the randomized solver to the fluid simulation of CCP-2D GEC. Field differences between the solvers and the computational efficiency at different dimensions of the restart are examined in separate comparisons, including both the single-machine and the cluster benchmarks, to assess the benefit during the complete time advancement. Finally, $27$ voltage-pressure-frequency (v-p-f) combinations are used to examine the persistence of the discharge, periodic convergence, and the computational completion with \FIPSGEFC and ILU-sGMRES.

The remainder of the paper is organized as follows. Section~\ref{sec:model} introduces the physical model and the governing equations. Section~\ref{sec:scheme} presents the finite-volume discretizations on the nonuniform mesh and the numerical treatments. Section~\ref{sec:GMRES} describes the ILU-sGMRES solver. Section~\ref{sec:experiments} compares the different schemes and the linear solvers, examining the selected configuration across different operating conditions. Conclusions are given in Section~\ref{sec:conclusions}.

We use the following notation. For $X \in \mathbb{R}^{n\times n}$ and $b \in \mathbb{R}^n$, $X,b \ge 0$ means that all their entries are nonnegative. $\sigma_1(X)$ denotes the largest singular value of $X$. For a nonsingular matrix $A \in \mathbb{R}^{n\times n}$ and $b \in \mathbb{R}^n$, we use
\[
\norm{A}_2=\sigma_1(A), \qquad
\norm{b}_2=\sqrt{\sum_{i=0}^{n-1}b_i^2}, \qquad
\kappa_2(A)=\norm{A}_2\norm{A^{-1}}_2.
\]

\section{Model of CCP-2D GEC}
\label{sec:model}
\begin{figure}[!htbp]
    \centering 
    \includegraphics[width=0.70\textwidth]{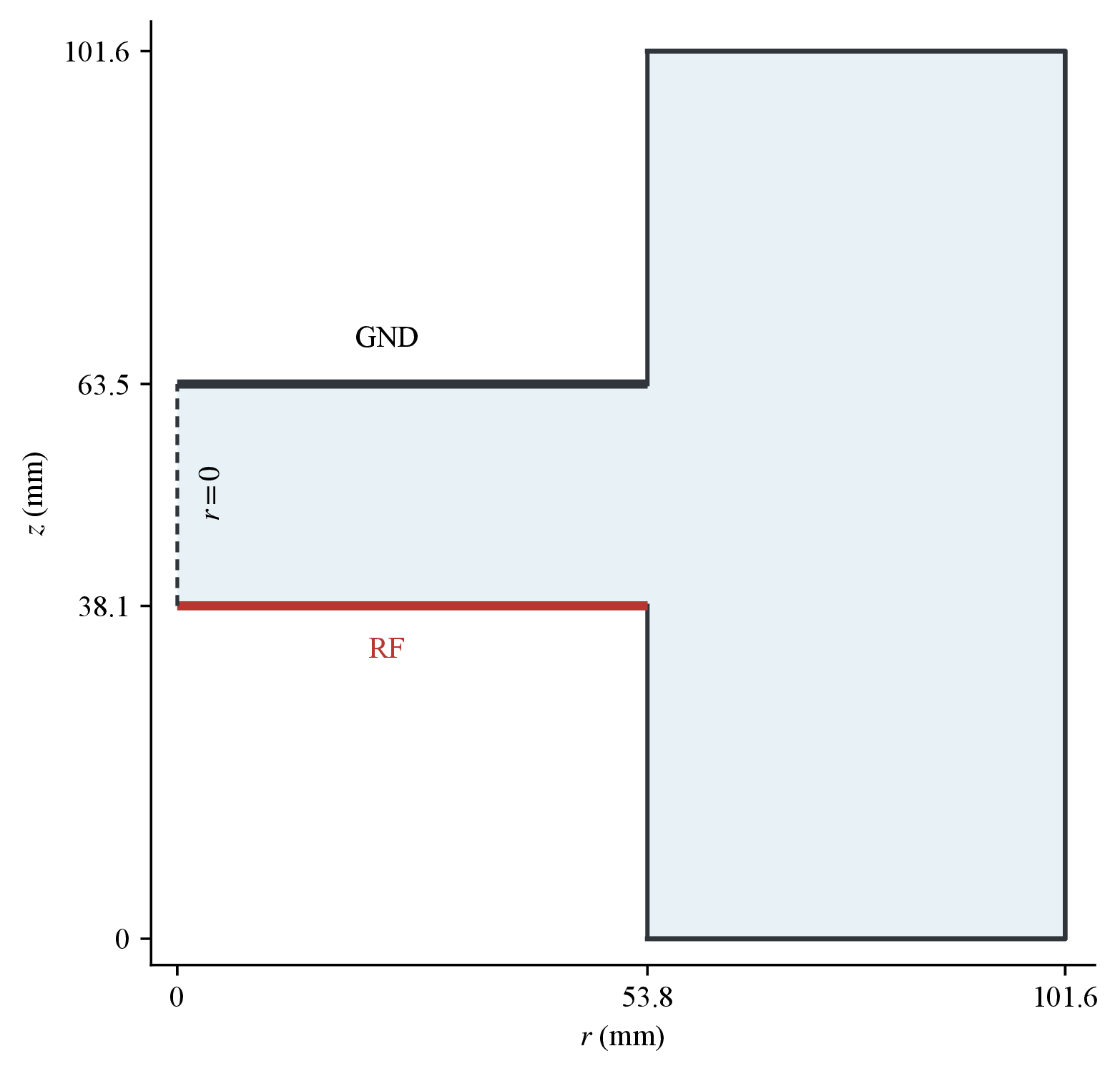}
    \caption{Axisymmetric computational geometry of CCP-2D GEC.} 
    \label{fig:2D} 
\end{figure}

\suppressfloats[t]
In this section, we introduce the model of the axisymmetric CCP-2D GEC with a system of the governing equations below. The reaction zone is shown in Figure~\ref{fig:2D}.

\begin{subequations}\label{eq:system}
\begin{align}
-\nabla\cdot(\epsilon_0\nabla\phi) &=e \cdot (n_+-n_e), \label{eq:poisson} \\
\frac{\partial n_e}{\partial t}+\nabla \cdot \mbox{J}_e &=S_e, \label{eq:1} \\
\frac{\partial n_+}{\partial t}+\nabla \cdot \mbox{J}_+ &=S_e, \label{eq:2}\\
\frac{\partial w_e}{\partial t}+\nabla\cdot \mbox{Q}_{e}-\mbox{G}&=S_{q}. \label{eq:3a}
\end{align}
\end{subequations}

In \eqref{eq:system}, \eqref{eq:poisson} is the Poisson's equation, with $\phi$ denoting the electric potential. $e$ and $\epsilon_{0}$ in \eqref{eq:poisson} are the elementary charge and vacuum permittivity. $\phi$ is determined by $n_{e}$ and $n_{+}$ in the continuity equations \eqref{eq:1} and \eqref{eq:2}, denoting the densities of the electron and ion, respectively. The fluxes of the particles, $\mbox{J}_{e}$ and $\mbox{J}_{+}$ in \eqref{eq:1}-\eqref{eq:3a}, are in the form of 
\begin{equation}
\mbox{J}_e =-D_e\nabla n_e+\mu_e n_e\nabla\phi, \quad
\mbox{J}_+ =-D_+\nabla n_+-\mu_+ n_+\nabla\phi. \label{eq:flux}
\end{equation}
$D_{e}$, $D_{+}$, $\mu_{e}$ and $\mu_{+}$ in \eqref{eq:flux} denote the diffusion coefficients and drift mobilities of $n_{e}$ and $n_{+}$, respectively. The transport coefficients used here satisfy $D_e\gg D_+$ and $\mu_e\gg\mu_+$. \eqref{eq:3a} is the electron energy equation with 
\begin{equation}
w_{e} = \frac{3}{2}n_{e}k_BT_{e}, \quad
\mbox{Q}_{e} = -\frac{5}{2}k_BD_{e}n_{e}\nabla T_{e}+\frac{5}{2}k_BT_{e}\mbox{J}_{e}, \quad G=e\mbox{J}_{e} \cdot \nabla\phi. \label{eq:fluxee}
\end{equation}
In \eqref{eq:fluxee}, $w_{e}$ and $\mbox{Q}_{e}$ are the electron energy and the flux of the electron energy. $T_{e}$ denotes the electron temperature in Kelvin in the governing equations. Values reported in electronvolts are converted using $T_e[\mathrm{eV}]=(k_B/e)T_e[\mathrm{K}]$. $\mbox{G}$ is the Joule heating term. $k_B>0$ in $w_{e}$ is the Boltzmann constant. For the electron energy equation in \eqref{eq:3a}, with 
$-e\mbox{J}_e \cdot \nabla \phi
=-e\nabla \cdot (\mbox{J}_{e}\phi)
+e\phi\nabla \cdot \mbox{J}_{e}$, we rewrite \eqref{eq:3a} into 
\begin{equation}
\frac{\partial w_e}{\partial t}+\nabla\cdot \mbox{Q}_{eg}+e\phi\nabla \cdot \mbox{J}_{e}=S_{q}, \label{eq:3}
\end{equation}
with
\begin{equation}
\mbox{Q}_{eg}=\mbox{Q}_{e}-e \cdot (\mbox{J}_{e}\phi). \label{eq:qeg}
\end{equation}
Here, $\mbox{Q}_{e}$ is defined in \eqref{eq:fluxee}. In this work, we focus on the numerical schemes for \eqref{eq:3} when considering the electron energy equation. In terms of the chemical reaction term $S_{e}$ and $S_{q}$ in \eqref{eq:1}-\eqref{eq:3a}, we have
\begin{equation}
S_{e} = k_{r}N_{0}n_{e}, \quad S_{q}=-H_{\mathrm{ion}}S_{e}-ek_{e}N_{0}n_{e}-n_{e}Q_{el}. \label{eq:source}
\end{equation}
In \eqref{eq:source}, $k_r$ and $k_e$ are temperature-dependent coefficients for the ionization source and excitation-energy loss, respectively, and are updated using $T_e$ obtained from \eqref{eq:3a}. $N_{0}>0$ is the density of the neutral gas within the domain. $H_{\mathrm{ion}}=2.512\times10^{-18}~\mathrm{J}$ is the energy loss per direct-ionization event; excitation and elastic-collision losses are included separately. $Q_{el}$ is the elastic collisional energy loss rate per electron which is in the form of
\begin{equation}
Q_{el}=3k_B(T_{e}-T_{g}) \cdot \frac{\nu_m m_{e}}{m_{Ar}}. \label{eq:qel}
\end{equation}
In \eqref{eq:qel}, $T_{g}$ is temperature of the neutral gas. $\nu_{m}$ is the frequency of the electron momentum-transfer collision. $m_{e}$ and $m_{Ar}$ are the masses of the electron and a neutral argon atom. They are all positive constants.

\section{Numerical scheme of CCP-2D GEC}
\label{sec:scheme}
This section describes the numerical discretization of the axisymmetric GEC CCP model.

\subsection{Mesh Configuration and Geometric Relations}
\begin{figure}[!htbp]
    \centering 
    \includegraphics[width=0.75\linewidth]{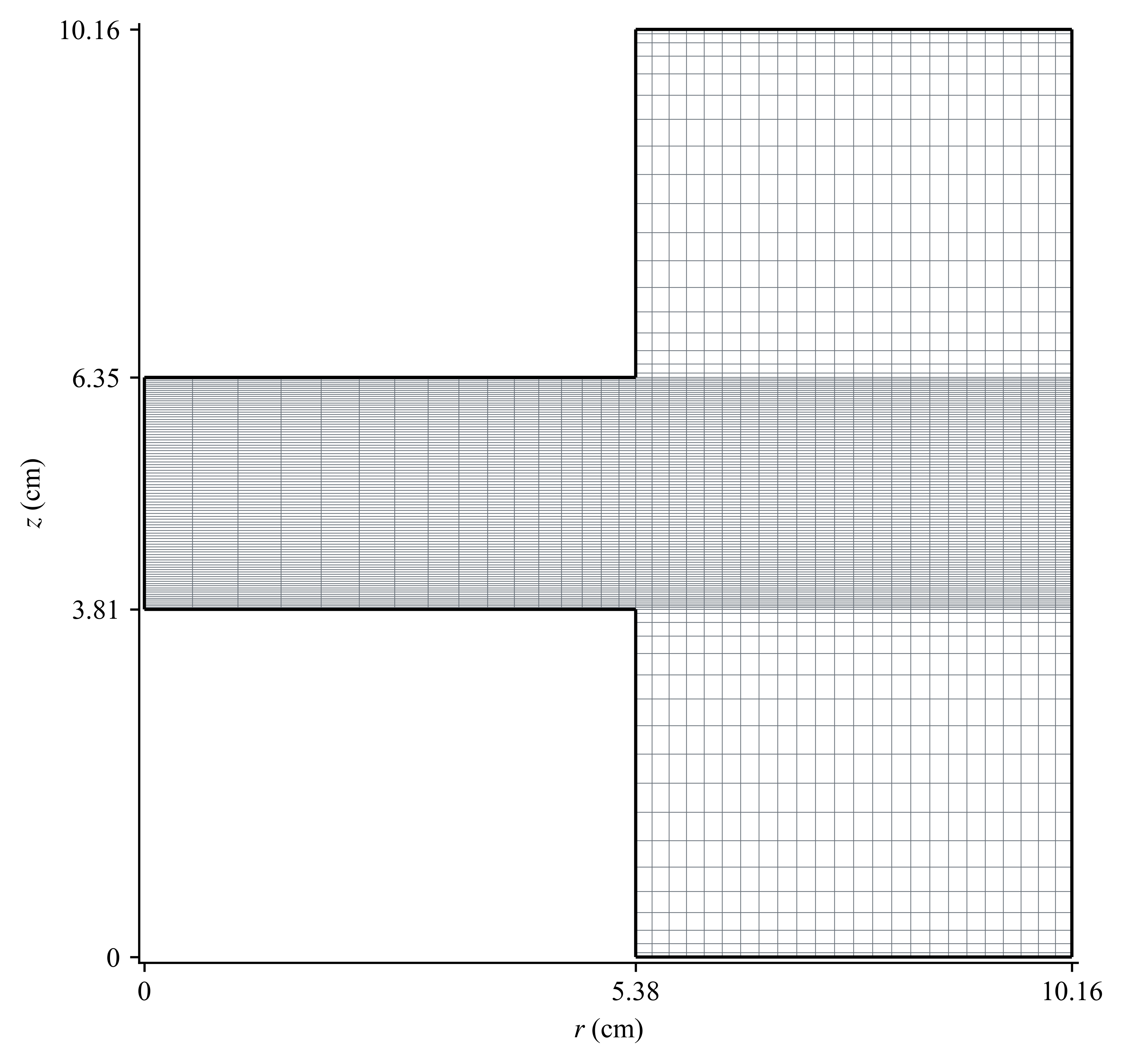}
    \caption{Mesh configuration of CCP-2D GEC.} 
    \label{fig:mesh} 
\end{figure}

For the reaction zone in Figure~\ref{fig:2D}, we adopt an axisymmetric configuration derived from a 3D cylindrical coordinate system, which reduces the 3D physical problem to a two-dimensional computational domain. The domain uses a nonuniform structured mesh with local refinement near the sheaths, as shown in Figure~\ref{fig:mesh}. The refined cells resolve steep sheath-region gradients, while a coarser mesh in the bulk limits computational cost.

As illustrated in the coordinate framework, the center of an arbitrary cell $P$ is denoted by $(r_{i}, z_{j})$, where $\Delta r_{ij}$ and $\Delta z_{ij}$ represent its horizontal and vertical grid spacings, respectively. Due to the cylindrical symmetry, each cell in the 2D domain represents a 3D coaxial ring physically. The four surrounding faces of the cell are designated as 'North' ($n$), 'South' ($s$), 'East' ($e$) and 'West' ($w$), sequentially.

Based on the geometric integration over the cell, the volume $V_{p}$ and the surface areas $A_{p,l}$ of its corresponding faces with $l \in \{n, s, e, w\}$ can be expressed as
\begin{equation} \label{eq:tm}
\begin{split}
V_p &=2\pi r_{i}\,\Delta r_{ij}\,\Delta z_{ij},\quad
A_{p,e}=2\pi r_{i+\frac12}\Delta z_{ij},\quad
A_{p,w}=2\pi r_{i-\frac12}\Delta z_{ij}, \\
A_{p,n} &=A_{p,s}=2\pi r_i\,\Delta r_{ij}. 
\end{split}
\end{equation}
In \eqref{eq:tm}, $r_{i\pm\frac{1}{2}}$ denote the radial coordinates at the east and west interfaces of the cell. To facilitate the discretization of the governing equations in \eqref{eq:system} using the finite volume method (FVM), the ratios of the face areas to the total cell volume, which are defined as $F_{p,l} = \frac{A_{p,l}}{V_p}$, are introduced. With \eqref{eq:tm}, the geometric scale factors $F_{p,l}$ for the respective faces are given by
\begin{equation} \label{eq:bizhi}
F_{p,e}=\frac{r_{i+\frac12}}{r_i\Delta r_{ij}},\quad
F_{p,w}=\frac{r_{i-\frac12}}{r_i\Delta r_{ij}},\quad
F_{p,n}=F_{p,s}=\frac1{\Delta z_{ij}}.
\end{equation}
These area-to-volume ratios enter the finite-volume flux balances in cylindrical coordinates.

\subsection{Boundary conditions and some settings}
For the numerical schemes of the axisymmetric CCP-2D GEC, we start with the boundary conditions. We prescribe the following particle and electron-energy boundary fluxes for the 2D GEC model. As shown in Figure~\ref{fig:2D}, there are four types of the boundary surfaces in the geometry of the 2D GEC: the axis of symmetry, upper electrode, lower electrode and the grounded outer wall. In terms of the variables and fluxes at the axis of symmetry (z-axis) in the cylindrical coordinates for the cell $P$, we have
\begin{equation}
\left.\dfrac{\partial\phi}{\partial r}\right|_{r=0}=0, \quad \mbox{J}_{e,p,b} =0, \quad
\mbox{J}_{+,p,b}=0, \quad 
\mbox{Q}_{eg,p,b}=0. \label{eq:bound}
\end{equation}
For the upper/lower electrodes and the grounded outer wall, the boundary conditions are in the form of 
\begin{align}
\mbox{J}_{+,p,b} &=\max\left(-\mu_{+}n_{+,p} \cdot \frac{\phi_{b}-\phi_{p}}{d_{p,l}},0\right), \label{eq:v+jb} \\
\mbox{J}_{e,p,b} &=v_{e,p}n_{e,p}-\gamma \cdot \mbox{J}_{+,b}, \label{eq:neb} \\
\mbox{Q}_{eg,p,b} &=\frac{5}{2}k_BT_{e,p}v_{e,p}n_{e,p}-\frac{5}{3}\gamma k_BT_{e,p}\mbox{J}_{+,p,b}-e\mbox{J}_{e,p,b}\phi_{p,b}, \label{eq:eqpb} \\
\phi_{p,b}& = \left\{
\begin{array}{ll}
0 & \mbox{the grounded outer wall} \\
\phi_{bottom}+\phi_{RF}\sin(2\pi f_{RF}t+\phi_{0bottom}) & \mbox{the lower electrode} \\
\phi_{top} & \mbox{the upper electrode}
\end{array}, \label{eq:phil}
\right.
\end{align}
with 
\begin{equation}
d_{p,l}=
\begin{cases}
\frac{\Delta r_{ij}}{2} & l=\{e,w\} \\
\frac{\Delta z_{ij}}{2} & l=\{n,s\}
\end{cases}, \quad v_{e,p} =\frac{1}{4} \cdot \sqrt{\frac{8k_BT_{e,p}}{\pi m_{e}}}. \label{eq:vepdpl}
\end{equation}
In \eqref{eq:phil}, $\phi_{\mathrm{bottom}}$ and $\phi_{\mathrm{top}}$ denote the electrode DC offsets, $\phi_{\mathrm{RF}}$, $f_{\mathrm{RF}}$ and $\phi_{0\mathrm{bottom}}$ are the applied RF amplitude, driving frequency and the initial phase, respectively. In the configuration of the baseline, the lower electrode is driven and the upper electrode is grounded with $\phi_{\mathrm{top}}=0$. $m_{e}$ in \eqref{eq:vepdpl} is the mass of the electron.

Except the boundary conditions, we provide some definitions and settings for the numerical schemes. Based on the fluxes in different faces, we define
\begin{equation} \label{eq:yl}
\mbox{Y}_{p,\mathrm{lout}}=
\begin{cases}
\mbox{Y}_{p,l} & l=\{n,e\} \\
-\mbox{Y}_{p,l} & l=\{s,w\}
\end{cases},
\end{equation}
with $\mbox{Y}=\{\mbox{J}_{e}, \mbox{J}_{+}, \mbox{Q}_{eg}, \mbox{G}, \nabla \phi\}$ in \eqref{eq:yl} and 
\begin{equation}
\mbox{G}_{p,l}=e\phi_{p} \cdot \mbox{J}_{e,p,l}, \label{eq:gl}
\end{equation}
for the cell $P$. For the 2D rectangular grid in the cylindrical coordinates, the spacings $d_{p,l}$ between the center of $P$, $(r_{i},z_{j})$, and those of its four neighboring cells are taken as
\begin{equation} \label{eq:d}
\begin{split}
d_{p,n} &=d_{i,j+}=z_{j+1}-z_{j}, \quad 
d_{p,e}=d_{i+,j}=r_{i+1}-r_{i}, \\
d_{p,s} &=d_{i,j-}=z_{j}-z_{j-1}, \quad
d_{p,w}=d_{i-,j}=r_{i}-r_{i-1}, 
\end{split}
\end{equation}
with $l=\{n,e,s,w\}$. Interior-face fluxes are defined in the positive coordinate direction: $+z$ for the north and south faces and $+r$ for the east and west faces. The outward signs are supplied separately by \eqref{eq:yl}. At each interior face, $L$ and $R$ denote the adjacent cells in increasing coordinate order, and the potential difference is $\delta\phi_l=\phi_R-\phi_L$. This convention is used consistently in the particle and energy fluxes below. Moreover, we take the upwind scheme in this work as 
\begin{equation}
c_{i + \frac{1}{2},j}^{u} = \left\{
\begin{array}{ll}
c_{i,j}, & \phi_{i+1,j} \ge \phi_{i,j} \\
c_{i+1,j}, & \phi_{i+1,j}<\phi_{i,j}
\end{array}, 
\right. \quad 
c_{i,j+\frac{1}{2}}^{u} = \left\{
\begin{array}{ll}
c_{i,j}, & \phi_{i,j+1} \ge \phi_{i,j} \\
c_{i,j+1}, & \phi_{i,j+1}<\phi_{i,j}
\end{array}.  \label{eq:wind}
\right.
\end{equation}
for the cell $P$ with the center $(r_{i},z_{j})$.

\subsection{The SG-based implicit scheme for the continuity and the electron energy equations}
We discretize the charged-species continuity and electron-energy equations using the SG scheme and the boundary conditions specified above. 

\subsubsection{Electron continuity equation}
For the electron continuity equation in \eqref{eq:1} with the fluxes and source term in \eqref{eq:flux} and \eqref{eq:source}, we integrate \eqref{eq:1} over the volume $V_{p}$ as
\begin{equation}
\int_{V_{p}}\frac{\partial n_e}{\partial t}dV + \int_{V_P} \nabla \cdot \mbox{J}_e dV = \int_{V_{p}}S_edV. \label{eq:integration}
\end{equation}
For $\int_{V_P} \nabla \cdot \mbox{J}_e dV$ in \eqref{eq:integration}, with the Gauss's divergence theorem, it becomes
\begin{equation}
\int_{V_{P}} \nabla \cdot \mbox{J}_{e} \, dV = \oint_{\partial P} \mbox{J}_{e} \cdot \mathbf{n} \, dA \approx \sum_{l \in \partial P} A_{p,l} \mbox{J}_{e,p,lout}. \label{eq:sandu}
\end{equation}
In \eqref{eq:sandu}, $l=\{n,s,e,w\}$. $A_{p,l}$ and $\mbox{J}_{e,p,lout}$ are defined in \eqref{eq:tm} and \eqref{eq:yl}. Combining \eqref{eq:sandu} with \eqref{eq:integration}, at the $n$-th time step, we take the implicit scheme in \eqref{eq:integration} and divide both sides by $V_{p}$. Thus,
\begin{equation}
\frac{n_{e,p}^{n+1}-n_{e,p}^{n}}{\Delta t}
+\sum_{l \in \partial P}F_{p,l}\mbox{J}_{e,p,lout}^{n+1}
=S_{e,p}^{n}. \label{eq:dis}
\end{equation}
In \eqref{eq:dis}, $F_{p,l}$ and $\mbox{J}_{e,p,lout}$ are defined in \eqref{eq:bizhi} and \eqref{eq:yl}. The source term $S_{e,p}^{n}$ is in the explicit form based on \eqref{eq:source} as
\begin{equation} \label{eq:esource}
S_{e,p}^{n}=k_r^{n}N_{0}n_{e,p}^{n}.
\end{equation}

\textbf{Interior faces} \\
For the flux $\mbox{J}_{e,p,l}$ of the interior faces, with the center of the cell $P$$(r_{i},z_{j})$, we use the SG scheme for \eqref{eq:1}. We define the Péclet numbers as
\begin{align} \label{eq:p}
\begin{split}
P_{e,i,j+} &=\frac{\mu_{e}}{D_{e}} \cdot (\phi_{i,j+1}-\phi_{i,j}), \quad
P_{e,i+,j} =\frac{\mu_{e}}{D_{e}} \cdot (\phi_{i+1,j}-\phi_{i,j}), \\
P_{e,i,j-} &=\frac{\mu_{e}}{D_{e}} \cdot (\phi_{i,j}-\phi_{i,j-1}), \quad
P_{e,i-,j} =\frac{\mu_{e}}{D_{e}} \cdot (\phi_{i,j}-\phi_{i-1,j}). 
\end{split}
\end{align}
With the Bernoulli function $B(x)=\frac{x}{e^{x}-1}$ and \eqref{eq:p}, we can write $\mbox{J}_{e,p,l}$ as
\begin{align} 
\mbox{J}_{e,p,n}=\mbox{J}_{e,i,j+} &=\frac{D_{e}}{d_{i,j+}} \cdot (B(-P_{e,i,j+})n_{e,i,j}-B(P_{e,i,j+})n_{e,i,j+1}), \label{eq:jen} \\
\mbox{J}_{e,p,e}=\mbox{J}_{e,i+,j} &=\frac{D_{e}}{d_{i+,j}} \cdot (B(-P_{e,i+,j})n_{e,i,j}-B(P_{e,i+,j})n_{e,i+1,j}), \label{eq:jee} \\
\mbox{J}_{e,p,s}=\mbox{J}_{e,i,j-} &=\frac{D_{e}}{d_{i,j-}} \cdot (B(-P_{e,i,j-})n_{e,i,j-1}-B(P_{e,i,j-})n_{e,i,j}), \label{eq:jes} \\
\mbox{J}_{e,p,w}=\mbox{J}_{e,i-,j} &=\frac{D_{e}}{d_{i-,j}} \cdot (B(-P_{e,i-,j})n_{e,i-1,j}-B(P_{e,i-,j})n_{e,i,j}). \label{eq:jew}
\end{align}
In \eqref{eq:jen}-\eqref{eq:jew}, the $d$-values are defined in \eqref{eq:d}. We take $n_{e}$ in \eqref{eq:jen}-\eqref{eq:jew} at the $n+1$-th time step. Substituting \eqref{eq:jen}--\eqref{eq:jew} into \eqref{eq:dis} and applying \eqref{eq:yl} gives
\begin{equation} \label{eq:nei}
\frac{n_{e,i,j}^{n+1}-n_{e,i,j}^{n}}{\Delta t}
+F_{p,n} \cdot (\mbox{J}_{e,i,j+}^{n+1}-\mbox{J}_{e,i,j-}^{n+1})+F_{p,e} \cdot \mbox{J}_{e,i+,j}^{n+1}-F_{p,w} \cdot \mbox{J}_{e,i-,j}^{n+1}
=S_{e,i,j}^{n}.
\end{equation}

\textbf{Boundaries} \\
When some faces of the cell $P$ are on the boundary, similar to \eqref{eq:nei}, the form of the electron continuity equation incorporating the interior faces and the boundaries after discretization can be written as
\begin{equation} \label{eq:nebound}
\frac{n_{e,p}^{n+1}-n_{e,p}^{n}}{\Delta t}+\sum_{l\in\partial P_{\mathrm{int}}}F_{p,l,i}\mbox{J}_{e,p,lout}^{n+1}+
\sum_{l\in\partial P_{\mathrm{bnd}}}F_{p,l,b}\mbox{J}_{e,p,b}^{n+1}=
S_{e,p}^{n}.
\end{equation}
In \eqref{eq:nebound}, $\mbox{J}_{e,p,b}$ is taken in \eqref{eq:bound} and \eqref{eq:neb} according to the boundary type. $F_{p,l,i}$ and $F_{p,l,b}$ are the values in \eqref{eq:bizhi} for the interior faces and the boundaries, respectively. With \eqref{eq:neb}, we rearrange \eqref{eq:nebound} and we obtain
\begin{equation} \label{eq:nebound1}
\left(\frac{1}{\Delta t}+
\sum_{l\in\partial P_{\mathrm{bnd}}}F_{p,l,b}
v_{e,p}^{n}\right) \cdot n_{e,p}^{n+1}+
\sum_{l\in\partial P_{\mathrm{int}}}F_{p,l,i}
\mbox{J}_{e,p,lout}^{n+1}=\frac{n_{e,p}^{n}}{\Delta t}+S_{e,p}^{n}+\gamma\sum_{l\in\partial P_{\mathrm{bnd}}}F_{p,l,b}\mbox{J}_{+,p,b}^{n}.
\end{equation} 
In \eqref{eq:nebound1}, the electron-loss velocity and the secondary-emission ion flux are evaluated at time level $n$, while the electron density in the loss term is treated implicitly.

\subsubsection{Ion continuity equation}
For the ion continuity equation in \eqref{eq:2} with the fluxes and source term in \eqref{eq:flux} and \eqref{eq:source}, similar to \eqref{eq:integration} and \eqref{eq:sandu}, we use the implicit scheme at the $n+1$-th time step and we can have
\begin{equation} \label{eq:eq1+}
\frac{n_{+,p}^{n+1}-n_{+,p}^{n}}{\Delta t}
+\sum_{l \in \partial P}F_{p,l}\mbox{J}_{+,p,lout}^{n+1}
=S_{e,p}^{n}.
\end{equation}
$S_{e,p}^{n}$ in \eqref{eq:eq1+} is taken in the form of \eqref{eq:esource}. $\mbox{J}_{+,p,lout}^{n+1}$ is defined in \eqref{eq:yl} with $n_{+}^{n+1}$.

\textbf{Interior faces}
For the flux $\mbox{J}_{+,p,l}$ of the interior faces, similar to \eqref{eq:p}, for the cell $P$ with the center $(r_{i},z_{j})$, we define the following Péclet numbers: 
\begin{equation} \label{eq:p+}
\begin{split}
P_{+,i,j+} &=-\frac{\mu_{+}}{D_{+}} \cdot (\phi_{i,j+1}-\phi_{i,j}), \quad
P_{+,i+,j} =-\frac{\mu_{+}}{D_{+}} \cdot (\phi_{i+1,j}-\phi_{i,j}), \\
P_{+,i,j-} &=-\frac{\mu_{+}}{D_{+}} \cdot (\phi_{i,j}-\phi_{i,j-1}), \quad
P_{+,i-,j} =-\frac{\mu_{+}}{D_{+}} \cdot (\phi_{i,j}-\phi_{i-1,j}). 
\end{split}
\end{equation}
Similar to \eqref{eq:jen}-\eqref{eq:jew}, with $B(x)=\frac{x}{e^{x}-1}$, \eqref{eq:d} and \eqref{eq:p+}, we write $\mbox{J}_{+,p,l}$ in the SG scheme as
\begin{align}
\mbox{J}_{+,p,n}=\mbox{J}_{+,i,j+} &=\frac{D_{+}}{d_{i,j+}} \cdot (B(-P_{+,i,j+})n_{+,i,j}-B(P_{+,i,j+})n_{+,i,j+1}), \label{eq:j+n} \\
\mbox{J}_{+,p,e}=\mbox{J}_{+,i+,j} &=\frac{D_{+}}{d_{i+,j}} \cdot (B(-P_{+,i+,j})n_{+,i,j}-B(P_{+,i+,j})n_{+,i+1,j}), \label{eq:j+e} \\
\mbox{J}_{+,p,s}=\mbox{J}_{+,i,j-} &=\frac{D_{+}}{d_{i,j-}} \cdot (B(-P_{+,i,j-})n_{+,i,j-1}-B(P_{+,i,j-})n_{+,i,j}), \label{eq:j+s} \\
\mbox{J}_{+,p,w}=\mbox{J}_{+,i-,j} &=\frac{D_{+}}{d_{i-,j}} \cdot (B(-P_{+,i-,j})n_{+,i-1,j}-B(P_{+,i-,j})n_{+,i,j}). \label{eq:j+w} 
\end{align}
Substituting \eqref{eq:j+n}--\eqref{eq:j+w} into \eqref{eq:eq1+} and applying \eqref{eq:yl} gives
\begin{equation} \label{eq:n+i}
\frac{n_{+,i,j}^{n+1}-n_{+,i,j}^{n}}{\Delta t}
+F_{n} \cdot (\mbox{J}_{+,i,j+}^{n+1}-\mbox{J}_{+,i,j-}^{n+1})+F_{e} \cdot \mbox{J}_{+,i+,j}^{n+1}-F_{w} \cdot \mbox{J}_{+,i-,j}^{n+1}
=S_{e,i,j}^{n}.
\end{equation}

\textbf{Boundaries} \\
When some faces of the cell $P$ are on the boundary, with \eqref{eq:2} and similar to \eqref{eq:nebound}, we can get
\begin{equation} \label{eq:n+bound}
\frac{n_{+,p}^{n+1}-n_{+,p}^{n}}{\Delta t}+\sum_{l\in\partial P_{\mathrm{int}}}F_{p,l,i}\mbox{J}_{+,p,lout}^{n+1}+
\sum_{l\in\partial P_{\mathrm{bnd}}}F_{p,l,b}\mbox{J}_{+,p,b}^{n+1}=
S_{e,p}^{n}.
\end{equation}
In \eqref{eq:n+bound}, $\mbox{J}_{+,p,b}$ is defined in \eqref{eq:bound} and \eqref{eq:v+jb} for the corresponding boundary condition, using $n_+^{n+1}$. Therefore, we rewrite \eqref{eq:n+bound} into
\begin{equation} \label{eq:n+bound1}
(\frac{1}{\Delta t}+
\sum_{l\in\partial P_{\mathrm{bnd}}}F_{p,l,b} \cdot 
\frac{\partial \mbox{J}_{+,p,b}^{n+1}}{\partial n_{+,p}^{n+1}}) \cdot n_{+,p}^{n+1}+
\sum_{l\in\partial P_{\mathrm{int}}}F_{p,l,i}
\mbox{J}_{+,l,out}^{n+1}=\frac{n_{+,p}^{n}}{\Delta t}+S_{e,p}^{n}.
\end{equation}

\subsubsection{Electron energy equation}
For the electron energy equation \eqref{eq:3}, similar to \eqref{eq:sandu}, we have
\begin{equation}
\int_{V_{P}} \nabla \cdot \mbox{Q}_{eg} \, dV = \oint_{\partial P} \mbox{Q}_{eg} \cdot \mathbf{n} \, dA \approx \sum_{l \in \partial P} A_{l} \mbox{Q}_{eg,p,lout}. \label{eq:sandute}
\end{equation}
In \eqref{eq:sandute}, $\mbox{Q}_{eg}$ is defined in \eqref{eq:qeg}. Similar to \eqref{eq:dis} and \eqref{eq:eq1+}, we can get
\begin{equation} \label{eq:eqTe}
\frac{\frac{3}{2}k_Bn_{e,p}^{n+1}T_{e,p}^{n+1}-\frac{3}{2}k_Bn_{e,p}^{n}T_{e,p}^{n}}{\Delta t}
+\sum_{l \in \partial P}F_{p,l}\mbox{Q}_{eg,p,lout}^{n+1}
=S_{q,p}^{n}-\sum_{l \in \partial P}F_{p,l}\mbox{G}_{p,lout}^{n},
\end{equation}
based on \eqref{eq:fluxee} in the implicit form. In \eqref{eq:eqTe}, $\mbox{G}_{p,lout}^{n}$ with $\mbox{J}_{e,p,l}^{n}$ explicitly are defined in \eqref{eq:gl} and \eqref{eq:jen}-\eqref{eq:jew}. With \eqref{eq:qel} and \eqref{eq:esource}, $\mbox{S}_{q,p}^{n}$ is in the form of
\begin{equation} \label{eq:spqn}
\begin{split}
S_{q,p}^{n} &=-H_{\mathrm{ion}}S_{e,p}^{n}-ek_{e}^{n}N_{0}n_{e,p}^{n}-n_{e,p}^{n}Q_{el}^{n} \\ &=-H_{\mathrm{ion}}k_{r}^{n}N_{0}n_{e,p}^{n}-ek_{e}^{n}N_{0}n_{e,p}^{n}-n_{e,p}^{n} \cdot 3k_B(T_{e,p}^{n}-T_{g}) \cdot \frac{\nu_m m_{e}}{m_{Ar}}.
\end{split}
\end{equation}

\textbf{Interior faces} \\
For the flux $\mbox{Q}_{eg}$ of the interior faces, we define the Péclet numbers as 
\begin{equation} \label{eq:pt}
\begin{split}
P_{T,i,j+} &=\frac{\mbox{J}_{e,i,j+} \cdot d_{i,j+}}{D_{e} n_{e,i,j+\frac{1}{2}}^{u}}, \quad 
P_{T,i+,j} =\frac{\mbox{J}_{e,i+,j} \cdot d_{i+,j}}{D_{e} n_{e,i+\frac{1}{2},j}^{u}}, \\
P_{T,i,j-} &=\frac{\mbox{J}_{e,i,j-} \cdot d_{i,j-}}{D_{e} n_{e,i,j-\frac{1}{2}}^{u}}, \quad
P_{T,i-,j} =\frac{\mbox{J}_{e,i-,j} \cdot d_{i-,j}}{D_{e} n_{e,i-\frac{1}{2},j}^{u}},
\end{split}
\end{equation} 
with the upwind schemes defined in \eqref{eq:wind}. Using $B(x)=\frac{x}{e^{x}-1}$ and the Péclet numbers in \eqref{eq:pt}, we write $\mbox{Q}_{eg}$ in \eqref{eq:qeg} as
\begin{align}
\begin{split}
\mbox{Q}_{eg,p,n}=\mbox{Q}_{eg,i,j+} =&\frac{5}{2}k_Bn_{e,i,j+\frac{1}{2}}^{u} \cdot \frac{D_{e}}{d_{i,j+}} \cdot (B(-P_{T,i,j+})T_{e,i,j}-B(P_{T,i,j+})T_{e,i,j+1}) \\
&-e \cdot \mbox{J}_{e,i,j+}\phi_{i,j+\frac{1}{2}}^{u}, 
\end{split} \label{eq:qen} \\
\begin{split}
\mbox{Q}_{eg,p,e}=\mbox{Q}_{eg,i+,j} =&\frac{5}{2}k_Bn_{e,i+\frac{1}{2},j}^{u} \cdot \frac{D_{e}}{d_{i+,j}} \cdot (B(-P_{T,i+,j})T_{e,i,j}-B(P_{T,i+,j})T_{e,i+1,j}) \\
&-e \cdot \mbox{J}_{e,i+,j}\phi_{i+\frac{1}{2},j}^{u}, 
\end{split} \label{eq:qee} \\
\begin{split}
\mbox{Q}_{eg,p,s}=\mbox{Q}_{eg,i,j-} =&\frac{5}{2}k_Bn_{e,i,j-\frac{1}{2}}^{u} \cdot \frac{D_{e}}{d_{i,j-}} \cdot (B(-P_{T,i,j-})T_{e,i,j-1}-B(P_{T,i,j-})T_{e,i,j}) \\
&-e \cdot \mbox{J}_{e,i,j-}\phi_{i,j-\frac{1}{2}}^{u}, 
\end{split} \label{eq:qes} \\
\begin{split}
\mbox{Q}_{eg,p,w}=\mbox{Q}_{eg,i-,j} =&\frac{5}{2}k_Bn_{e,i-\frac{1}{2},j}^{u} \cdot \frac{D_{e}}{d_{i-,j}} \cdot (B(-P_{T,i-,j})T_{e,i-1,j}-B(P_{T,i-,j})T_{e,i,j}) \\
&-e \cdot \mbox{J}_{e,i-,j}\phi_{i-\frac{1}{2},j}^{u}.
\end{split} \label{eq:qew} 
\end{align}
Substituting \eqref{eq:qen}--\eqref{eq:qew} into \eqref{eq:eqTe} gives
\begin{equation} \label{eq:diste}
\begin{split}
\frac{\frac{3}{2}n_{e,i,j}^{n+1}k_BT_{e,i,j}^{n+1}-\frac{3}{2}n_{e,i,j}^{n}k_BT_{e,i,j}^{n}}{\Delta t}
&+F_{n} \cdot (\mbox{Q}_{eg,i,j+}^{n+1}-\mbox{Q}_{eg,i,j-}^{n+1})+F_{e} \cdot \mbox{Q}_{eg,i+,j}^{n+1} \\ &-F_{w} \cdot \mbox{Q}_{eg,i-,j}^{n+1}=S_{q,i,j}^{n}-\sum_{l \in \partial P}F_{l}\mbox{G}_{p,lout}^{n}. 
\end{split} 
\end{equation} 

\textbf{Boundaries} \\
When some faces of the cell $P$ are on the boundary, similar to \eqref{eq:nebound} and \eqref{eq:n+bound}, the electron energy equation incorporating both the interior faces and the boundaries after discretization can be written as
\begin{equation} \label{eq:Tebound}
\frac{\frac{3}{2}n_{e,i,j}^{n+1}k_BT_{e,i,j}^{n+1}-\frac{3}{2}n_{e,i,j}^{n}k_BT_{e,i,j}^{n}}{\Delta t}+\sum_{l\in\partial P_{\mathrm{int}}}F_{p,l,i}\mbox{Q}_{eg,l,out}^{n+1}+
\sum_{l\in\partial P_{\mathrm{bnd}}}F_{p,l,b}Q_{eg,p,b}^{n+1}=
S_{q,p}^{n}-H_{p}^{n}.
\end{equation}
In \eqref{eq:Tebound}, $Q_{eg,p,b}$ is taken in \eqref{eq:bound} and \eqref{eq:eqpb} according to the boundary type. We define $H_{p}^{n}=\sum\limits_{l\in\partial P_{\mathrm{int}}}F_{p,l,i}\mbox{G}_{p,lout}^{n}-
\sum\limits_{l\in\partial P_{\mathrm{bnd}}}F_{p,l,b}\mbox{G}_{p,b}^{n}$. We rewrite \eqref{eq:Tebound} into
\begin{equation} \label{eq:Tebound1}
\begin{split}
(\frac{3}{2}k_Bn_{e,p}^{n+1} \cdot \frac{1}{\Delta t}+
\sum_{l\in\partial P_{\mathrm{bnd}}}F_{p,l,b} \cdot 
\frac{\partial \mbox{Q}_{eg,p,b}^{n+1}}{\partial T_{e,p}^{n+1}}) \cdot T_{e,p}^{n+1} &+
\sum_{l\in\partial P_{\mathrm{int}}}F_{p,l,i}
\mbox{Q}_{eg,p,lout}^{n+1} \\ &=\frac{3}{2}k_Bn_{e,p}^{n} \cdot \frac{T_{e,p}^{n}}{\Delta t}+S_{q,p}^{n}-H_{p}^{n}.
\end{split}
\end{equation}

\subsection{The SG-based semi-implicit scheme for the Poisson's equation}
We turn to the Poisson's equation. \eqref{eq:poisson} is equivalent to
\begin{equation}
\nabla\cdot(\epsilon_0\nabla\phi)=e \cdot (n_e-n_+). \label{eq:poissoni}
\end{equation}
For \eqref{eq:poissoni}, when we take a semi-implicit form for $n_{e}$ in the RHS at the $n+1$-th time step, we can have
\begin{equation}
\nabla\cdot(\epsilon_0\nabla\phi^{n+1}) =e \cdot (n_e^{n+1}-n_+^{n}). \label{eq:sipoisson}
\end{equation}
For the electron continuity equation in \eqref{eq:1}, we take
\begin{equation}
n_e^{n+1} =n_e^{n}-\Delta t\,\nabla\cdot \mbox{J}_e^{\,n+1}+\Delta t\,S_e^n. \label{eq:rece} 
\end{equation}
Combining \eqref{eq:rece} with \eqref{eq:sipoisson} and we can get
\begin{equation}
\nabla\cdot(\epsilon_0\nabla\phi^{n+1})+
e\Delta t\,\nabla\cdot \mbox{J}_e^{\,n+1}=
e(n_e^n-n_+^n)+e\Delta t\,S_e^n. \label{eq:involve}
\end{equation}

\textbf{Interior faces} \\
Using the Gauss's divergence theorem and for the cell $P$ with all faces in the interior, we can have
\begin{equation} \label{eq:involvefv}
\sum_{l\in\partial P}
\epsilon_0
(\nabla\phi^{n+1}_{p,lout})F_{p,l}+
e\Delta t
\sum_{l \in \partial P}
\mbox{J}_{e,p,lphiout}^{n+1}F_{p,l}
=e(n_{e,p}^n-n_{+,p}^n)+e\Delta t S_{e,p}^n,
\end{equation}
similar to \eqref{eq:dis} and \eqref{eq:eq1+}. The predictor fluxes defined below are coordinate-directed face fluxes; their outward signs follow \eqref{eq:yl}. The densities are frozen at time level $n$, whereas the potential differences depend on $\phi^{n+1}$. We define $\mbox{J}_{e,lphiout}$ with $l=\{n,e,s,w\}$ as
\begin{align}
\mbox{J}_{e,p,nphi}^{n+1} &=\frac{D_{e}}{d_{i,j+}}
\cdot (B(-P_{\phi,i,j+})n_{e,i,j}^{n}-B(P_{\phi,i,j+})n_{e,i,j+1}^{n}), \label{eq:sgjn} \\
\mbox{J}_{e,p,sphi}^{n+1} &=\frac{D_{e}}{d_{i,j-}}
\cdot (B(-P_{\phi,i,j-})n_{e,i,j-1}^{n}-B(P_{\phi,i,j-})n_{e,i,j}^{n}), \label{eq:sgjs} \\
\mbox{J}_{e,p,ephi}^{n+1} &=\frac{D_{e}}{d_{i+,j}}
\cdot (B(-P_{\phi,i+,j})n_{e,i,j}^{n}-B(P_{\phi,i+,j})n_{e,i+1,j}^{n}),
\label{eq:sgje} \\
\mbox{J}_{e,p,wphi}^{n+1} &=\frac{D_{e}}{d_{i-,j}}
\cdot (B(-P_{\phi,i-,j})n_{e,i-1,j}^{n}-B(P_{\phi,i-,j})n_{e,i,j}^{n}), \label{eq:sgjw}
\end{align}
In \eqref{eq:involvefv}, we define 
\begin{align} \label{eq:t}
\begin{split}
\nabla \phi_{p,n}^{n+1} &=\frac{\phi_{i,j+1}^{n+1}-\phi_{i,j}^{n+1}}{d_{i,j+}}, \quad
\nabla \phi_{p,e}^{n+1} =\frac{\phi_{i+1,j}^{n+1}-\phi_{i,j}^{n+1}}{d_{i+,j}}, \\
\nabla \phi_{p,s}^{n+1} &=\frac{\phi_{i,j}^{n+1}-\phi_{i,j-1}^{n+1}}{d_{i,j-}}, \quad
\nabla \phi_{p,w}^{n+1} =\frac{\phi_{i,j}^{n+1}-\phi_{i-1,j}^{n+1}}{d_{i-,j}},
\end{split}
\end{align}
with the $d$-values defined in \eqref{eq:d}. Moreover, in \eqref{eq:sgjn}-\eqref{eq:sgjw}, we have
\begin{align} \label{eq:pphi}
\begin{split}
P_{\phi,p,n} &= P_{\phi,i,j+}=\frac{\mu_{e}}{D_{e}} \cdot (\phi_{i,j+1}^{n+1}-\phi_{i,j}^{n+1}), \\
P_{\phi,p,e} &= P_{\phi,i+,j}=\frac{\mu_{e}}{D_{e}} \cdot (\phi_{i+1,j}^{n+1}-\phi_{i,j}^{n+1}), \\
P_{\phi,p,s} &= P_{\phi,i,j-}=\frac{\mu_{e}}{D_{e}} \cdot (\phi_{i,j}^{n+1}-\phi_{i,j-1}^{n+1}), \\
P_{\phi,p,w} &= P_{\phi,i-,j}=\frac{\mu_{e}}{D_{e}} \cdot (\phi_{i,j}^{n+1}-\phi_{i-1,j}^{n+1}). 
\end{split}
\end{align}
Substituting \eqref{eq:sgjn}--\eqref{eq:t} into \eqref{eq:involvefv} and applying \eqref{eq:yl} gives
\begin{equation} \label{eq:rewritesg}
\begin{split}
  & F_{p,n} \cdot \left[ \epsilon_0 \cdot \frac{\phi_{i,j+1}^{n+1} - \phi_{i,j}^{n+1}}{d_{i,j+}} \right. \\
  &\qquad\left. + e\Delta t \cdot \frac{D_{e}}{d_{i,j+}} \cdot \bigl( B(-P_{\phi,i,j+})n_{e,i,j}^{n} - B(P_{\phi,i,j+})n_{e,i,j+1}^{n} \bigr) \right] \\
  - & F_{p,s} \cdot \left[ \epsilon_0 \cdot \frac{\phi_{i,j}^{n+1} - \phi_{i,j-1}^{n+1}}{d_{i,j-}} \right. \\
  &\qquad\left. + e\Delta t \cdot \frac{D_{e}}{d_{i,j-}} \cdot \bigl( B(-P_{\phi,i,j-})n_{e,i,j-1}^{n} - B(P_{\phi,i,j-})n_{e,i,j}^{n} \bigr) \right] \\
  + & F_{p,e} \cdot \left[ \epsilon_0 \cdot \frac{\phi_{i+1,j}^{n+1} - \phi_{i,j}^{n+1}}{d_{i+,j}} \right. \\
  &\qquad\left. + e\Delta t \cdot \frac{D_{e}}{d_{i+,j}} \cdot \bigl( B(-P_{\phi,i+,j})n_{e,i,j}^{n} - B(P_{\phi,i+,j})n_{e,i+1,j}^{n} \bigr) \right] \\
  - & F_{p,w} \cdot \left[ \epsilon_0 \cdot \frac{\phi_{i,j}^{n+1} - \phi_{i-1,j}^{n+1}}{d_{i-,j}} \right. \\
  &\qquad\left. + e\Delta t \cdot \frac{D_{e}}{d_{i-,j}} \cdot \bigl( B(-P_{\phi,i-,j})n_{e,i-1,j}^{n} - B(P_{\phi,i-,j})n_{e,i,j}^{n} \bigr) \right] \\
  & = e \cdot (n_{e,i,j}^{n} - n_{+,i,j}^{n}) + e\Delta t S_{e,i,j}^{n}.
\end{split}
\end{equation}

For the semi-implicit scheme in \eqref{eq:rewritesg}, we rewrite \eqref{eq:sgjn}-\eqref{eq:sgjw} into the functions of $\delta \phi^{n+1}$ as
\begin{align}
\begin{split}
\mbox{J}_{e,p,nphi}(\delta \phi^{{n+1}}) =&\frac{D_{e}}{d_{i,j+}} \cdot [B\Big(-\frac{\mu_{e}}{D_{e}} \cdot (\phi_{i,j+1}^{n+1}-\phi_{i,j}^{n+1})\Big)n_{e,i,j}^{n} \\
&-B\Big(\frac{\mu_{e}}{D_{e}} \cdot (\phi_{i,j+1}^{n+1}-\phi_{i,j}^{n+1})\Big)n_{e,i,j+1}^{n}], 
\end{split} \label{eq:sgjnout} \\
\begin{split}
\mbox{J}_{e,p,sphi}(\delta \phi^{n+1}) =&\frac{D_{e}}{d_{i,j-}} \cdot [B\Big(-\frac{\mu_{e}}{D_{e}} \cdot (\phi_{i,j}^{n+1}-\phi_{i,j-1}^{n+1})\Big)n_{e,i,j-1}^{n} \\
&-B\Big(\frac{\mu_{e}}{D_{e}} \cdot (\phi_{i,j}^{n+1}-\phi_{i,j-1}^{n+1})\Big)n_{e,i,j}^{n}], 
\end{split} \label{eq:sgjsout} \\
\begin{split}
\mbox{J}_{e,p,ephi}(\delta \phi^{n+1}) =&\frac{D_{e}}{d_{i+,j}} \cdot [B\Big(-\frac{\mu_{e}}{D_{e}} \cdot (\phi_{i+1,j}^{n+1}-\phi_{i,j}^{n+1})\Big)n_{e,i,j}^{n} \\
&-B\Big(\frac{\mu_{e}}{D_{e}} \cdot (\phi_{i+1,j}^{n+1}-\phi_{i,j}^{n+1})\Big)n_{e,i+1,j}^{n}],
\end{split} \label{eq:sgjeout} \\
\begin{split}
\mbox{J}_{e,p,wphi}(\delta \phi^{n+1}) =&\frac{D_{e}}{d_{i-,j}} \cdot [B\Big(-\frac{\mu_{e}}{D_{e}} \cdot (\phi_{i,j}^{n+1}-\phi_{i-1,j}^{n+1})\Big)n_{e,i-1,j}^{n} \\
&-B\Big(\frac{\mu_{e}}{D_{e}} \cdot (\phi_{i,j}^{n+1}-\phi_{i-1,j}^{n+1})\Big)n_{e,i,j}^{n}]. 
\end{split} \label{eq:sgjwout}
\end{align}
For each interior face, write $\delta\phi_l=\phi_R-\phi_L$ in the positive coordinate direction and freeze $n_{e,L}$ and $n_{e,R}$ at time level $n$. Linearizing the SG flux about $\delta\phi_l^n$ gives
\begin{equation}
 J_{e,l\phi}(\delta\phi_l^{n+1})
 \approx J_{e,l\phi}(\delta\phi_l^n)
 +a_l^n(\delta\phi_l^{n+1}-\delta\phi_l^n),
 \label{eq:approx}
\end{equation}
where the derivative is evaluated at the current face P\'eclet number,
\begin{equation}
\begin{split}
 a_l^n&=\left.\frac{\partial J_{e,l\phi}}{\partial\delta\phi_l}\right|_{\delta\phi_l^n}
 =\frac{\mu_e}{d_l}\left[-B'(-P_l^n)n_{e,L}^n-B'(P_l^n)n_{e,R}^n\right],\\
 P_l^n&=\frac{\mu_e}{D_e}\delta\phi_l^n.
\end{split}
\label{eq:conduct}
\end{equation}
Here $d_l$ is the distance between the adjacent cell centers, as defined in \eqref{eq:d}. The Bernoulli derivative is
$B'(x)=[(e^x-1)-xe^x]/(e^x-1)^2$ for $x\ne0$, with the continuous extension $B'(0)=-1/2$.
The linearized flux and its constant term are therefore
\begin{align}
 J_{e,l\phi}^{n+1}&\approx c_l^n+a_l^n\delta\phi_l^{n+1}, \label{eq:approx1}\\
 c_l^n&=J_{e,l\phi}(\delta\phi_l^n)-a_l^n\delta\phi_l^n. \label{eq:approx2}
\end{align}
The arithmetic-mean density appears only in the small-P\'eclet-number limit:
\begin{equation}
 a_l^n\longrightarrow\frac{\mu_e}{d_l}\overline n_{e,l}^{\,n},
 \qquad \overline n_{e,l}^{\,n}=\frac{n_{e,L}^n+n_{e,R}^n}{2},
 \qquad P_l^n\longrightarrow0.
 \label{eq:12}
\end{equation}
The linearization in \eqref{eq:conduct} retains the derivatives at $P_l^n$ rather than replacing them by their zero-field limits. Substitution into \eqref{eq:rewritesg} gives the linear equation for an interior cell:
\begin{equation}
\begin{split}
 \sum_{l\in\partial P}\eta_lF_{p,l}
 \left(\frac{\epsilon_0}{d_l}+e\Delta t\,a_l^n\right)
 \delta\phi_l^{n+1}
 &=e(n_{e,p}^n-n_{+,p}^n)+e\Delta t S_{e,p}^n\\
 &\quad-e\Delta t\sum_{l\in\partial P}\eta_lF_{p,l}c_l^n,
\end{split}
\label{eq:innerpoisson}
\end{equation}
where $\eta_n=\eta_e=1$ and $\eta_s=\eta_w=-1$. Thus, each constant face-flux contribution carries the same area-to-volume factor and $e\Delta t$ factor as the corresponding predictor flux in \eqref{eq:involvefv}.

\textbf{Boundaries} \\
When some faces of the cell $P$ are on the boundary, similar to \eqref{eq:involvefv}, we have
\begin{equation} \label{eq:rewrite1}
\begin{split}
&\sum_{l\in\partial P_{int}}
\epsilon_0
(\nabla\phi^{n+1}_{p,lout})F_l+\sum_{l\in\partial P_{bnd}}
\epsilon_0
(\nabla\phi^{n+1}_{p,b,lout})F_l \\+
&e\Delta t
\sum_{l \in \partial P_{int}}
\mbox{J}_{e,p,lphiout}^{n+1}F_l+
e\Delta t
\sum_{l \in \partial P_{bnd}}
\mbox{J}_{e,p,lphiout}^{n+1}F_l \\
&=e(n_{e,p}^n-n_{+,p}^n)+e\Delta t S_{e,p}^n.
\end{split}
\end{equation}
When $l \in \partial P_{bnd}$, we take $\mbox{J}_{e,p,lphiout}=\mbox{J}_{e,p,b}$ which has been defined in \eqref{eq:bound} and \eqref{eq:neb}. $\nabla\phi^{n+1}_{p,lout}$ in \eqref{eq:rewrite1} is defined in \eqref{eq:yl} for the interior faces with $l \in \{n,e,s,w\}$. For $\nabla \phi_{p,b,lout}$ with $l \in \partial P_{bnd}$, we take
\begin{equation} \label{eq:boundt}
\begin{split}
\nabla\phi_{p,b,n}=\frac{\phi_{b,n}-\phi_{p}}{d_{p,n}}, \quad \nabla\phi_{p,b,e}=\frac{\phi_{b,e}-\phi_{p}}{d_{p,e}}, \\
\nabla\phi_{p,b,s}=\frac{\phi_{p}-\phi_{b,s}}{d_{p,s}}, \quad
\nabla\phi_{p,b,w}=\frac{\phi_{p}-\phi_{b,w}}{d_{p,w}}.
\end{split}
\end{equation}
Here, $d_{p,l}$ is defined in \eqref{eq:vepdpl}. $\phi_{b,l}$ is taken in \eqref{eq:phil} for the grounded outer wall and the upper/lower electrodes. For the axis of symmetry, we take
\begin{equation}
\nabla\phi_{p,b,l}=0. \label{eq:pbl}
\end{equation}
In terms of $\nabla\phi^{n+1}_{p,b,lout}$, similar to \eqref{eq:yl}, we let
\begin{equation}
\nabla\phi^{n+1}_{p,b,lout}=
\begin{cases}
\nabla\phi^{n+1}_{p,b,l} & l=\{n,e\} \\
-\nabla\phi^{n+1}_{p,b,l} & l=\{s,w\}
\end{cases},
\end{equation}
with $\nabla\phi^{n+1}_{p,b,l}$ defined in \eqref{eq:boundt}.

\subsection{Fluxes with the convection-diffusion term}
For the fluxes of $n_{e}$, $\mbox{J}_{e}$, in \eqref{eq:flux}, except \eqref{eq:jen}-\eqref{eq:jew} with the SG scheme, for the cell $P$ with the center $(r_{i},z_{j})$, we can also write $\mbox{J}_{l}$ with $l=\{n,e,s,w\}$ in the form with the traditional convection-diffusion term as
\begin{align}
\mbox{J}_{e,p,n} &=\mbox{J}_{e,i,j+}=-D_e \cdot \frac{n_{e,i,j+1}-n_{e,i,j}}{d_{i,j+}}+\mu_{e}n_{e,i,j+}^{u} \cdot \frac{\phi_{i,j+1}-\phi_{i,j}}{d_{i,j+}}, \label{eq:jenc} \\
\mbox{J}_{e,p,e} &=\mbox{J}_{e,i+,j}=-D_e \cdot \frac{n_{e,i+,j}-n_{e,i,j}}{d_{i+,j}}+\mu_{e}n_{e,i+,j}^{u} \cdot \frac{\phi_{i+,j}-\phi_{i,j}}{d_{i+,j}}, \label{eq:jeec} \\
\mbox{J}_{e,p,s} &=\mbox{J}_{e,i,j-}=-D_e \cdot \frac{n_{e,i,j}-n_{e,i,j-}}{d_{i,j-}}+\mu_{e}n_{e,i,j-}^{u} \cdot \frac{\phi_{i,j}-\phi_{i,j-1}}{d_{i,j-}}, \label{eq:jesc} \\
\mbox{J}_{e,p,w} &=\mbox{J}_{e,i-,j}=-D_e \cdot \frac{n_{e,i,j}-n_{e,i-1,j}}{d_{i-,j}}+\mu_{e}n_{e,i-\frac{1}{2},j}^{u} \cdot \frac{\phi_{i,j}-\phi_{i-1,j}}{d_{i-,j}}, \label{eq:jewc} 
\end{align}
For the conventional electron flux, the electron density in the upwind scheme is selected by the sign of the electron drift velocity $\mu_e\,\partial_l\phi$ on $l=\{n,e,s,w\}$. The diffusion term uses the centered difference of the electron densities in neighboring cells, with the $d$-values defined in \eqref{eq:d}. Similarly, the fluxes $\mbox{J}_{+,l}$ with the convection diffusion term can be written as
\begin{align}
\mbox{J}_{+,p,n} &=\mbox{J}_{+,i,j+}=-D_+ \cdot \frac{n_{+,i,j+1}-n_{+,i,j}}{d_{i,j+}}-\mu_{+}n_{+,i,j} \cdot \frac{\phi_{i,j+1}-\phi_{i,j}}{d_{i,j+}}, \label{eq:j+nc} \\
\mbox{J}_{+,p,e} &=\mbox{J}_{+,i+,j}=-D_+ \cdot \frac{n_{+,i+,j}-n_{+,i,j}}{d_{i+,j}}-\mu_{+}n_{+,i,j} \cdot \frac{\phi_{i+,j}-\phi_{i,j}}{d_{i+,j}}, \label{eq:j+ec} \\
\mbox{J}_{+,p,s} &=\mbox{J}_{+,i,j-}=-D_+ \cdot \frac{n_{+,i,j}-n_{+,i,j-}}{d_{i,j-}}-\mu_{+}n_{+,i,j} \cdot \frac{\phi_{i,j}-\phi_{i,j-1}}{d_{i,j-}}, \label{eq:j+sc} \\
\mbox{J}_{+,p,w} &=\mbox{J}_{+,i-,j}=-D_+ \cdot \frac{n_{+,i,j}-n_{+,i-1,j}}{d_{i-,j}}-\mu_{+}n_{+,i,j} \cdot \frac{\phi_{i,j}-\phi_{i-1,j}}{d_{i-,j}}, \label{eq:j+wc} 
\end{align}
For the conventional electron-energy flux, the diffusive coefficient uses the arithmetic mean $\overline n_{e,l}=(n_{e,L}+n_{e,R})/2$ at each face $l$. The upwind temperature $T_{e,l}^{u}$ is chosen according to the sign of $\mbox{J}_{e,l}$ rather than the velocity of the electron drift alone. The potential on the face in the electrostatic contribution is the arithmetic mean $\overline\phi_l=(\phi_L+\phi_R)/2$. This potential-flux contribution and the corresponding electrostatic work are included in the right-hand sides of the adjacent-cell equations.
For the flux $\mbox{Q}_{eg}$ of the electron energy, we take
\begin{align}
\begin{split}
\mbox{Q}_{eg,p,n}=\mbox{Q}_{eg,i,j+} =&-\frac{5}{2}k_BD_{e}\overline n_{e,i,j+\frac{1}{2}} \cdot \frac{T_{e,i,j+1}-T_{e,i,j}}{d_{i,j+}}+\frac{5}{2}k_BT_{e,i,j+\frac{1}{2}}^{u}\mbox{J}_{e,i,j+}\\
&-e \cdot \mbox{J}_{e,i,j+}\overline{\phi}_{i,j+}, 
\end{split} \label{eq:qenc} \\
\begin{split}
\mbox{Q}_{eg,p,e}=\mbox{Q}_{eg,i+,j} =&-\frac{5}{2}k_BD_{e}\overline n_{e,i+\frac{1}{2},j} \cdot \frac{T_{e,i+1,j}-T_{e,i,j}}{d_{i+,j}}+\frac{5}{2}k_BT_{e,i+\frac{1}{2},j}^{u}\mbox{J}_{e,i+,j}\\
&-e \cdot \mbox{J}_{e,i+,j}\overline{\phi}_{i+,j}, 
\end{split} \label{eq:qeec} \\
\begin{split}
\mbox{Q}_{eg,p,s}=\mbox{Q}_{eg,i,j-} =&-\frac{5}{2}k_BD_{e}\overline n_{e,i,j-\frac{1}{2}} \cdot \frac{T_{e,i,j}-T_{e,i,j-1}}{d_{i,j-}}+\frac{5}{2}k_BT_{e,i,j-\frac{1}{2}}^{u}\mbox{J}_{e,i,j-}\\
&-e \cdot \mbox{J}_{e,i,j-}\overline{\phi}_{i,j-}, 
\end{split} \label{eq:qesc} \\
\begin{split}
\mbox{Q}_{eg,p,w}=\mbox{Q}_{eg,i-,j} =&-\frac{5}{2}k_BD_{e}\overline n_{e,i-\frac{1}{2},j} \cdot \frac{T_{e,i,j}-T_{e,i-1,j}}{d_{i-,j}}+\frac{5}{2}k_BT_{e,i-\frac{1}{2},j}^{u}\mbox{J}_{e,i-,j}\\
&-e \cdot \mbox{J}_{e,i-,j}\overline{\phi}_{i-,j}.
\end{split} \label{eq:qewc} 
\end{align}
In \eqref{eq:qewc}, the values of $\mbox{J}_{e}$ are defined in \eqref{eq:jenc}-\eqref{eq:jewc}. In terms of the semi-implicit scheme for the Poisson's equation, the steps are similar to that with the SG scheme. We only need to replace \eqref{eq:jen}-\eqref{eq:jew} with \eqref{eq:jenc}-\eqref{eq:jewc} for the semi-implicit scheme. The boundary conditions follow \eqref{eq:bound}-\eqref{eq:wind}.

\subsection{Solving $\phi^{n+1}$, $n_{e}^{n+1}$, $n_{+}^{n+1}$ and $T_{e}^{n+1}$}
For the simulation of the axisymmetric CCP-2D GEC with the SG scheme, we compute the variables in the order of $\phi$-$n_{e}$-$n_{+}$-$T_{e}$ separately. The four fields are solved sequentially, with implicit transport and the stated lagged coefficients and source terms. With the linearized interior equation \eqref{eq:innerpoisson} and the boundary contributions in \eqref{eq:rewrite1}, we can compute the electric potential $\phi^{n+1}$ through solving the linear system
\begin{equation}
\textbf{A}_{\phi}^{n}x^{n+1}=\textbf{b}_{\phi}^{n}, \label{eq:ax=bphi}
\end{equation}
with $n_{e}^{n}$ and $n_{+}^{n}$. For the electron density $n_{e}^{n+1}$, with \eqref{eq:nei} and \eqref{eq:nebound1}, the electron density $n_{e}^{n+1}$ must be obtained by solving 
\begin{equation}
\textbf{A}_{e}^{n}x^{n+1}=\textbf{b}_{e}^{n}, \label{eq:ax=bne}
\end{equation}
with $\phi^{n+1}$. In terms of the ion density $n_{+}^{n+1}$, based on \eqref{eq:n+i} and \eqref{eq:n+bound1}, we can compute $n_{+}^{n+1}$ by solving the linear system 
\begin{equation}
\textbf{A}_{+}^{n}x^{n+1}=\textbf{b}_{+}^{n}, \label{eq:ax=bn+}
\end{equation}
with $\phi^{n+1}$ and $n_{e}^{n+1}$. The same as before, based on \eqref{eq:diste} and \eqref{eq:Tebound1}, we can compute $T_{e}^{n+1}$ with
\begin{equation}
\textbf{A}_{T}^{n}x^{n+1}=\textbf{b}_{T}^{n}. \label{eq:ax=bte}
\end{equation}

In \eqref{eq:ax=bphi}-\eqref{eq:ax=bte}, matrices for the charged species and the electron energy all have the sparse nearest-neighbor structure. For a nonsingular $M$-matrix with a componentwise nonnegative RHS, the exact solution for the linear system is componentwise nonnegative. Whether these conditions hold depends on the assembled coefficients, source terms, contributions of the boundary and the time step. The numerical safeguards described in Section~\ref{sec:protection} supplement the discretization during the time advancement. The time-advancement procedure is summarized in Algorithm~\ref{alg:ccp2d}.

For the conventional electron-energy fluxes, the signs of the diagonal and off-diagonal entries of $A_T$ depend on the assembled transport and source terms. The computational costs of the complete conventional and SG-based schemes are compared in Section~\ref{sec:experiments}.

\begin{algorithm}
\caption{Numerical simulation of the CCP-2D GEC}
\label{alg:ccp2d}
\begin{algorithmic}[1]
\REQUIRE Initial values $n_e^0, n_+^0, T_e^0, \phi^{0}$, $T_{0}=0, n=0$, time step $\Delta t$, determined mesh, final simulation time $T_{\max}$.
\ENSURE Final values of the variables $n_e^T, n_+^T, T_e^T, \phi^T$.

\REPEAT
    \STATE Solve \eqref{eq:ax=bphi} to compute  $\phi^{n+1}$.
    \STATE Solve \eqref{eq:ax=bne} to compute $n_{e}^{n+1}$.
    \STATE Solve \eqref{eq:ax=bn+} to compute $n_{+}^{n+1}$.
    \STATE Solve \eqref{eq:ax=bte} to compute $T_{e}^{n+1}$.
    \STATE Increment iteration and update time: $n \leftarrow n + 1$, $T \leftarrow T_{0} + n\Delta t$.
\UNTIL{$T \ge T_{\max}$}
\end{algorithmic}
\end{algorithm}

For the explicit \FEPL scheme, the fluid equations are advanced using the fluxes and electric field at time level $n$. The updated charged-species densities are then used to solve the Poisson's equation. Thus, the implemented sequence is
\begin{equation}
 (n_e^n,n_+^n,w_e^n,\phi^n)
 \xrightarrow{\text{explicit fluid update}}
 (n_e^{n+1},n_+^{n+1},w_e^{n+1})
 \xrightarrow{\text{Poisson solve}} \phi^{n+1}.
\end{equation}
After the fluid update, the electrostatic solve is based on
\begin{equation}
\nabla\cdot(\epsilon_0\nabla\phi^{n+1}) =e(n_e^{n+1}-n_+^{n+1}). \label{eq:epoisson}
\end{equation}
The explicit fluid update uses the old-time-level fluxes and source terms. For the electron continuity equation, we take
\begin{align}
\frac{n_{e,p}^{n+1}-n_{e,p}^{n}}{\Delta t}
+\sum_{l \in \partial P}F_{p,l}\mbox{J}_{e,p,lout}^{n}
=S_{e,p}^{n}, \label{eq:enei} \\
\frac{n_{e,p}^{n+1}-n_{e,p}^{n}}{\Delta t}+\sum_{l\in\partial P_{\mathrm{int}}}F_{p,l,i}\mbox{J}_{e,p,lout}^{n}+
\sum_{l\in\partial P_{\mathrm{bnd}}}F_{p,l,b}\mbox{J}_{e,p,b}^{n}=
S_{e,p}^{n}.\label{eq:eneo}
\end{align}
For the ion continuity equation, we take
\begin{align}
\frac{n_{+,p}^{n+1}-n_{+,p}^{n}}{\Delta t}
+\sum_{l \in \partial P}F_{p,l}\mbox{J}_{+,p,lout}^{n}
=S_{e,p}^{n}, \label{eq:en+i} \\
\frac{n_{+,p}^{n+1}-n_{+,p}^{n}}{\Delta t}+\sum_{l\in\partial P_{\mathrm{int}}}F_{p,l,i}\mbox{J}_{+,p,lout}^{n}+
\sum_{l\in\partial P_{\mathrm{bnd}}}F_{p,l,b}\mbox{J}_{+,p,b}^{n}=
S_{e,p}^{n}. \label{eq:en+o}
\end{align}
For the electron energy equation, we take
\begin{align}
\frac{\frac{3}{2}n_{e,i,j}^{n+1}k_BT_{e,i,j}^{n+1}-\frac{3}{2}n_{e,i,j}^{n}k_BT_{e,i,j}^{n}}{\Delta t} 
&+F_{n} \cdot (\mbox{Q}_{eg,i,j+}^{n}-\mbox{Q}_{eg,i,j-}^{n})+F_{e} \cdot \mbox{Q}_{eg,i+,j}^{n} \nonumber \\ &-F_{w} \cdot \mbox{Q}_{eg,i-,j}^{n} =S_{q,i,j}^{n}-\sum_{l \in \partial P}F_{l}\mbox{G}_{p,lout}^{n}, \label{eq:etei} \\
\frac{\frac{3}{2}n_{e,i,j}^{n+1}k_BT_{e,i,j}^{n+1}-\frac{3}{2}n_{e,i,j}^{n}k_BT_{e,i,j}^{n}}{\Delta t} 
&+\sum_{l\in\partial P_{\mathrm{int}}}F_{p,l,i}\mbox{Q}_{eg,l,out}^{n}+ \sum_{l\in\partial P_{\mathrm{bnd}}}F_{p,l,b}Q_{eg,p,b}^{n} \nonumber \\ &= S_{q,p}^{n}-H_{p}^{n}. \label{eq:eteo}
\end{align}
$n_{e}^{n+1}$, $n_{+}^{n+1}$ and $T_{e}^{n+1}$ can be updated through \eqref{eq:enei}-\eqref{eq:eteo}.

\subsection{Numerical bounds and corrections}\label{sec:protection}
Lower bounds are applied to the charged-species densities and the conserved electron energy, and a relative-change limiter is used for the chemical source terms. The electron-energy bound is constructed from the prescribed density floor; the local electron temperature is then obtained from the corrected energy and updated electron density. The number of corrections is recorded separately from linear-solver convergence and RF-cycle variation. For \FEPL, the cumulative volume-integrated energy added by the electron-energy floor is also recorded. Section~\ref{sec:experiments} reports the correction counts and fractions alongside the field comparisons.

\section{ILU-preconditioned sketched GMRES}
\label{sec:GMRES}
The time advancement requires repeated solutions of the sparse linear systems in \eqref{eq:ax=bphi}-\eqref{eq:ax=bte}. We use the sketched GMRES (sGMRES) \cite{nakatsukasa2024} with incomplete LU (ILU) preconditioning. This section introduces the sketched least-squares formulation, the truncated Arnoldi process and the preconditioned algorithm used in the simulations.

\subsection{Sketched GMRES}
We consider the linear system
\begin{equation}
Ax=b,
\label{eq:ax=b}
\end{equation}
where $A\in\mathbb{C}^{n\times n}$ is nonsingular and $b\in\mathbb{C}^{n}$ is known. Given an initial guess $x_0$ and the initial residual is $r_0=b-Ax_0$. A Krylov subspace method seeks an approximation of the form $x_d=x_0+By$, where the columns of
$B \in \mathbb{C}^{n\times d}$ span
$\mathcal{K}_d(A,r_0)$ and $y\in\mathbb{C}^{d}$.
In the methods with the restart, $d$ is the maximum dimension of the subspace within each restart cycle.

Standard GMRES minimizes the residual over this subspace:
\begin{equation}
\min_{y\in\mathbb{C}^{d}}\norm{ABy-r_0}_2.
\label{eq:target}
\end{equation}
An orthonormal basis is constructed using the Arnoldi process. Orthogonalizing each new vector against all the previously generated vectors requires $\mathcal{O}(nd^2)$ operations per restart cycle. A larger $d$ retains more search directions before restarting, but increases the cost of the orthogonalization and the storage.

sGMRES reduces the least-squares problem using a random projection \cite{nakatsukasa2024,numerical,rgs,tool}. Let
$S \in \mathbb{C}^{s\times n}$ be a sketching matrix with $s\ll n$. Suppose that, for some $\epsilon\in(0,1)$, $S$ satisfies
\begin{equation}
\sqrt{1-\epsilon}\,\norm{v}_2
\leq \norm{Sv}_2
\leq \sqrt{1+\epsilon}\,\norm{v}_2,
\qquad
v\in\mathcal{V},
\label{eq:subspace_embedding}
\end{equation}
where
$\mathcal{V}=\operatorname{span}\{r_0,\operatorname{range}(AB)\}$.
This embedding property ensures that the sketch approximately preserves the norms of the residuals considered in \eqref{eq:target}. Gaussian projections, subsampled randomized Hadamard transforms (SRHT) and CountSketch are possible choices, with different embedding requirements and computational costs. For sGMRES, the sketched problem is
\begin{equation}
\hat{y}
=
\argmin_{y\in\mathbb{C}^{d}}
\norm{S(ABy-r_0)}_2
=
\argmin_{y\in\mathbb{C}^{d}}
\norm{Cy-g}_2,
\label{eq:sketched_ls}
\end{equation}
where $C=SAB\in\mathbb{C}^{s\times d}$ and
$g=Sr_0\in\mathbb{C}^{s}$.
Let $y_o$ be an exact minimizer of \eqref{eq:target}. Under the embedding assumption in \eqref{eq:subspace_embedding},
\begin{equation}
\begin{split}
\norm{AB\hat{y}-r_0}_2
&\leq
\frac{1}{\sqrt{1-\epsilon}}
\norm{S(AB\hat{y}-r_0)}_2 \\
&\leq
\frac{1}{\sqrt{1-\epsilon}}
\norm{S(ABy_o-r_0)}_2 \\
&\leq
\sqrt{\frac{1+\epsilon}{1-\epsilon}}
\norm{ABy_o-r_0}_2.
\end{split}
\label{eq:inequality}
\end{equation}
Thus, the sketched minimizer has a residual bounded by a factor $h=\sqrt{(1+\epsilon)/(1-\epsilon)}$ times the minimum residual attainable in the same subspace. The bound follows from the embedding property in \eqref{eq:subspace_embedding}. The residual of the original linear system is used for convergence testing.

The reduction in the basis-construction cost comes from relaxing the full orthogonality. In sGMRES, a $k$-truncated Arnoldi process orthogonalizes each new vector against only the most recent $k$ basis vectors, with $k\ll d$. For the unpreconditioned operator, the recurrence has the form
\begin{equation}
Ab_j
=
\sum_{i=\max(1,j-k+1)}^{j+1}h_{ij}b_i.
\label{eq:recurrence}
\end{equation}
For $i\leq j$, the coefficients $h_{ij}$ are obtained during the local orthogonalization. When two passes are used, they include the contributions from both passes. The remaining vector and its normalization are
\[
w_j
=
Ab_j-
\sum_{i=\max(1,j-k+1)}^{j}h_{ij}b_i,
\qquad
h_{j+1,j}=\norm{w_j}_2,
\qquad
b_{j+1}=\frac{w_j}{h_{j+1,j}},
\]
provided that $h_{j+1,j}\neq0$.
The local orthogonalization requires $\mathcal{O}(ndk)$ operations per cycle, compared with $\mathcal{O}(nd^2)$ for the full orthogonalization.

During the basis construction, the matrix actions $Ab_j$ are also used to form the columns of $C=SAB$. The additional cost of sketching depends on the chosen projection. Then, the reduced least-squares problem is solved using QR factorization. For a full-column-rank matrix $C$, a thin QR factorization $C=QR$ gives
$\hat{y}=R^{-1}Q^{\mathsf{H}}g$ and the approximation is updated as
\begin{equation}
\hat{x}=x_0+B\hat{y}.
\end{equation}
The corresponding sketched residual norm is
$\hat{r}_{\mathrm{est}}=\norm{(I-QQ^{\mathsf{H}})g}_2$.
Under the embedding assumption, it estimates the residual norm of the system to which the sketch is applied. For the left-preconditioned formulation used below, this is the preconditioned residual. The original-system residual is evaluated separately for the tests of convergence.

\subsection{ILU preconditioning}
The sparse systems arising from the discretization of equations in CCP can be difficult to solve because of their nonsymmetry and the range of the transport and the coupling scales. We apply the incomplete LU factorization (ILU) as the preconditioning to improve the Krylov convergence. With a nonsingular preconditioner $P$, the left-preconditioned system is
\begin{equation}
P^{-1}Ax=P^{-1}b.
\label{eq:preconditioning}
\end{equation}
The basis is initialized with
$\widetilde{r}_0=P^{-1}(b-Ax_0)$ and the Arnoldi process uses the operator $P^{-1}A$. Accordingly, the sketched least-squares formulation in \eqref{eq:sketched_ls} uses
$C=SP^{-1}AB$ and $g=SP^{-1}r_0$.

ILU provides an approximate triangular factorization of a sparse matrix \cite{saad2003}. Exact LU factorization can introduce the substantial fill-in, increasing the storage and the costs of factorization. ILU limits the retained fill according to the selected variant, together with its fill and drop parameters as
\begin{equation}
A=LU-R_0,
\label{eq:ilu}
\end{equation}
where $L$ is unit lower triangular, $U$ is upper triangular and $R_0=LU-A$ is the error of factorization. The preconditioner is $P=LU$, whose sparsity pattern need not coincide with that of $A$. Applying $P^{-1}$ to a vector $g$ requires forward and backward substitutions in the form of
\begin{equation}
Ly=g,
\qquad
Uz=y.
\label{eq:ilu_solves}
\end{equation}

Both ILU-GMRES and ILU-sGMRES use the same preconditioning settings, convergence tolerance, maximum iteration budget and restart dimension $d$ in the comparisons. The local orthogonalization window $k$ applies only to sGMRES. Although truncated orthogonalization reduces the basis-construction cost, the overall benefit also depends on the iteration count, sketching cost and solution of the reduced least-squares problem. These effects are assessed through the numerical comparisons in Section~\ref{sec:experiments}.

Algorithm~\ref{alg:ilusgmres} summarizes the implemented ILU-sGMRES procedure. It uses CountSketch and the two-pass local orthogonalization. The reduced problem is solved by column-pivoted QR factorization, with a numerical-rank decision for the potential rank-deficient systems. The stopping test is
$\norm{b-A\hat{x}}_2\leq\tau\max(1,\norm{b}_2)$. This is a mixed absolute-relative criterion. It becomes an absolute-residual test when $\norm{b}_2<1$. Its influence on the computed plasma fields is examined in Section~\ref{sec:exp-solver-accuracy}.

\begin{algorithm}
\caption{ILU-sGMRES with restart dimension $d$ and a $k$-truncated Arnoldi basis}
\label{alg:ilusgmres}
\begin{algorithmic}[1]
\REQUIRE $A\in\mathbb{C}^{n\times n}$, $b\in\mathbb{C}^{n}$,
initial guess $x_0$, restart dimension $d$, truncation window $k$,
maximum iteration count $N_{\max}$, residual tolerance $\tau$
\ENSURE Computed solution $\hat{x}$ and convergence status

\STATE Construct the ILU preconditioner $P\approx A$.
\STATE Set $d_0=\min(d,N_{\max})$,
$s=\min\{2(d_0+1),n\}$, and draw a CountSketch matrix
$S\in\mathbb{C}^{s\times n}$.
\STATE Set $\hat{x}\leftarrow x_0$ and
$N_{\mathrm{iter}}\leftarrow0$.

\WHILE{$N_{\mathrm{iter}}<N_{\max}$}
    \STATE Compute $r\leftarrow b-A\hat{x}$.
    \IF{$\norm{r}_2\leq\tau\max(1,\norm{b}_2)$}
        \STATE Return $\hat{x}$ with success.
    \ENDIF

    \STATE Compute $\widetilde{r}\leftarrow P^{-1}r$,
    $g\leftarrow S\widetilde{r}$, and
    $b_1\leftarrow\widetilde{r}/\norm{\widetilde{r}}_2$.

    \STATE Build $B=[b_1,\ldots,b_m]$ using
    $m_j=P^{-1}Ab_j$ and two-pass orthogonalization against
    the most recent $k$ basis vectors.
    Stop at numerical breakdown or after
    $\min(d,N_{\max}-N_{\mathrm{iter}},n)$ steps.

    \STATE Form $C=[Sm_1,\ldots,Sm_m]$ and compute
    the column-pivoted QR factorization $C\Pi=QR$.

    \IF{$\operatorname{rank}(C)=0$}
        \STATE Return $\hat{x}$ with failure.
    \ELSE
        \STATE Solve
        $\hat{y}=\argmin_z\norm{Cz-g}_2$
        using the rank-revealing column-pivoted QR factorization.
    \ENDIF

    \STATE Update $\hat{x}\leftarrow\hat{x}+B\hat{y}$ and
    $N_{\mathrm{iter}}\leftarrow N_{\mathrm{iter}}+m$.
\ENDWHILE

\STATE Return $\hat{x}$ with success if
$\norm{b-A\hat{x}}_2\leq\tau\max(1,\norm{b}_2)$;
otherwise return $\hat{x}$ with failure.
\end{algorithmic}
\end{algorithm}

Section~\ref{sec:experiments} compares ILU-GMRES and ILU-sGMRES in terms of the computed plasma fields, iteration counts and the wall-clock time of the complete simulations.

\section{Experimental results}
\label{sec:experiments}
In the numerical experiments, we compare the time-step sensitivity, plasma fields and the computational cost of the three numerical schemes. We also examine the influence of the linear solvers on the computed fields and the runtime, followed by the tests of the combination of the selected scheme and the solver under different operating conditions.

All the computations use the axisymmetric GEC geometry as shown in Figure~\ref{fig:2D} and a $40 \times 130$ nonuniform mesh. The baseline parameters are listed in Table~\ref{tab:v02-common-parameters}. The model includes the direct ionization and excitation, but excludes the metastable transport and the associated reactions. Unless otherwise stated, these parameters are used throughout the numerical experiments.

\begin{table}
  \centering
  \caption{Physical and numerical parameters of CCP-2D GEC}
  \label{tab:v02-common-parameters}
  \small
  \renewcommand{\arraystretch}{1.12}
  \begin{tabularx}{0.96\linewidth}{@{}l>{\raggedright\arraybackslash}X>{\raggedright\arraybackslash}X@{}}
    \toprule
    Category & Parameter & Value \\
    \midrule
    Gas state
      & Gas temperature $T_g$; reference pressure $p$
      & $300~\mathrm{K}$; $0.1~\mathrm{Torr}$ \\
    Gas state
      & Neutral number density $N_0$
      & $3.219\times10^{21}~\mathrm{m^{-3}}$ \\
    Excitation
      & Voltage amplitude $\phi_{\mathrm{RF}}$; frequency $f_{\mathrm{RF}}$
      & $75~\mathrm{V}$; $13.56~\mathrm{MHz}$ \\
    Electron transport
      & Mobility $\mu_e$; diffusion coefficient $D_e$
      & $300~\mathrm{m^2\,V^{-1}\,s^{-1}}$;
        $1.199\times10^3~\mathrm{m^2\,s^{-1}}$ \\
    Ion transport
      & Mobility $\mu_+$; diffusion coefficient $D_+$
      & $1.444~\mathrm{m^2\,V^{-1}\,s^{-1}}$;
        $6.42\times10^{-2}~\mathrm{m^2\,s^{-1}}$ \\
    Electrode boundary
      & Secondary-emission coefficient $\gamma$
      & $0.01$ \\
    Energy model
      & Energy loss per direct-ionization event $H_{\mathrm{ion}}$
      & $2.512\times10^{-18}~\mathrm{J}$ \\
    Initial state
      & $n_e^0$; $n_+^0$
      & $10^{13}~\mathrm{m^{-3}}$; $10^{13}~\mathrm{m^{-3}}$ \\
    Initial state
      & $T_e^0$; $\phi^0$
      & $4.00~\mathrm{eV}$ (equivalent to $4.64\times10^4~\mathrm{K}$);
        $0~\mathrm{V}$ \\
    Spatial grid
      & Nonuniform axisymmetric mesh $N_r\times N_z$
      & $40\times130$ \\
    \bottomrule
  \end{tabularx}
\end{table}

\subsection{Comparison of the numerical schemes}
\label{sec:exp-schemes}
The temporal resolution is expressed as the number of time steps per RF cycle as
\[
  N_{\mathrm{RF}}
  = \frac{T_{\mathrm{RF}}}{\Delta t}
  = \frac{1}{f_{\mathrm{RF}}\Delta t},
\]
where $T_{\mathrm{RF}}$ is the RF period. A larger $N_{\mathrm{RF}}$ corresponds to a smaller time step. The frequency is fixed at $13.56~\mathrm{MHz}$ in this subsection, with the corresponding values of $N_{\mathrm{RF}}$ and $\Delta t$ listed in the tables of the time-step comparison.

\subsubsection{Discretizations and the baseline discharge}
The three schemes differ in their time advancement, particle fluxes and the electron-energy treatment, as summarized in Table~\ref{tab:v02-discrete-combinations}. \FEPL denotes the forward-Euler fluid scheme with the lower-bound corrections (L: limited). It advances the fluid variables explicitly and solves the Poisson's equation using the updated charge density. \FIP denotes the conventional scheme with the implicit fluid advancement, a semi-implicit Poisson treatment and the conventional drift-diffusion fluxes. \FIPSGEFC combines the SG particle fluxes and an electron-energy flux correction (EFC) with an SG-consistent semi-implicit treatment of the Poisson's equation. Therefore, the comparison concerns the complete discretizations, including both the time advancement and the flux treatment.

\begin{table}
  \centering
  \caption{Time advancement and the spatial discretization of three schemes}
  \label{tab:v02-discrete-combinations}
  \small
  \renewcommand{\arraystretch}{1.12}
  \begin{tabularx}{\linewidth}{@{}lXXXX@{}}
    \toprule
    Scheme & Fluid update & Particle flux
      & Poisson treatment & Electron-energy treatment \\
    \midrule
    \FEPL
      & Explicit
      & Conventional drift-diffusion
      & Updated charge density
      & Conventional flux and boundary; energy floor \\
    \FIP
      & Implicit
      & Conventional drift-diffusion
      & Semi-implicit
      & Conventional flux and boundary \\
    \FIPSGEFC
      & Implicit
      & Scharfetter-Gummel
      & SG-consistent semi-implicit
      & SG flux correction; conventional boundary \\
    \bottomrule
  \end{tabularx}
\end{table}

\begin{figure}
  \centering
  \includegraphics[width=\linewidth]{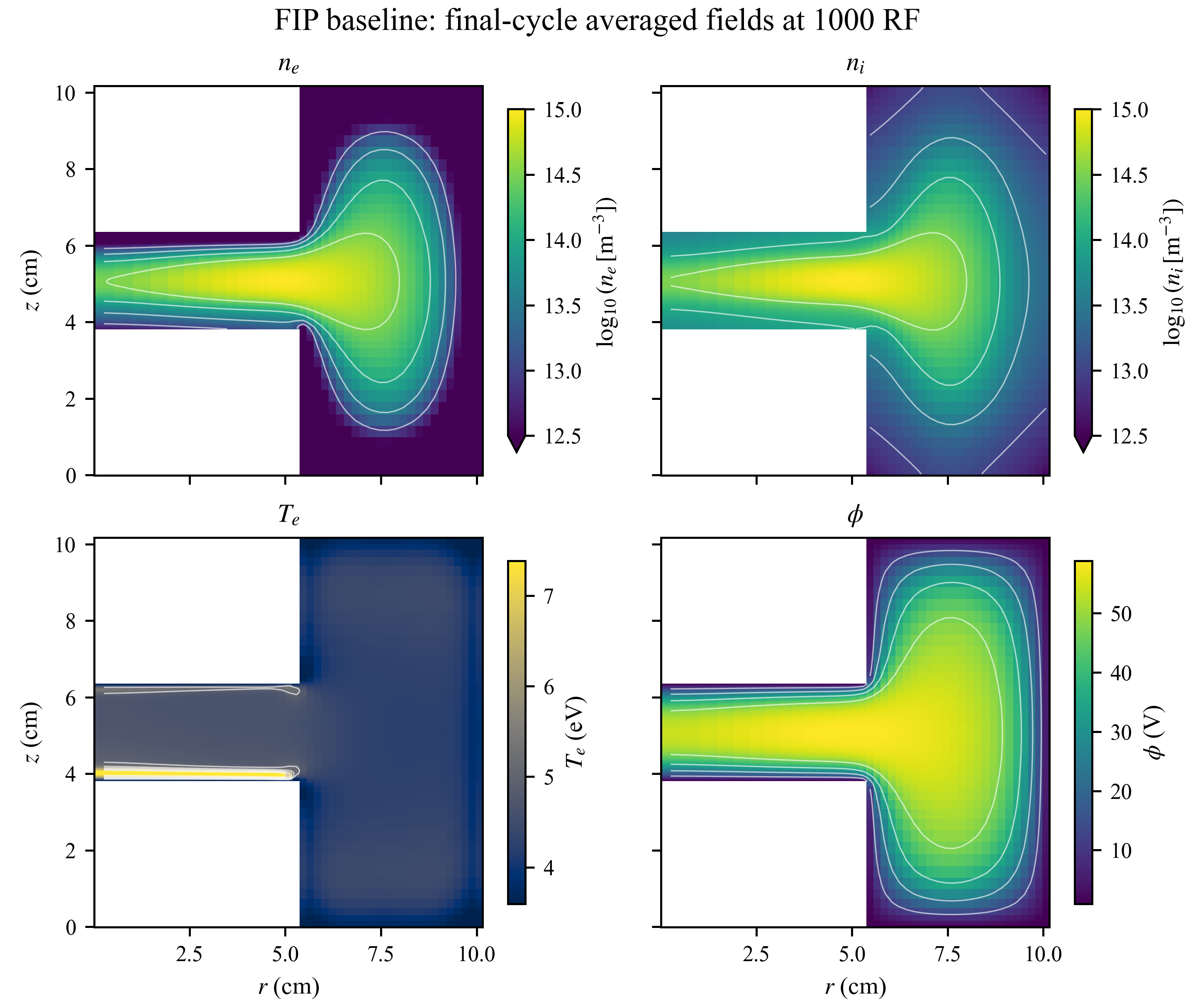}
  \caption{Time-weighted fields over the final complete RF cycle at $1000$ RF cycles, obtained with \FIP, \mbox{SparseLU} and
  $300$ steps/RF: $n_e$, $n_+$, $T_e$ and $\phi$}
  \label{fig:v02-baseline-fields}
\end{figure}

The baseline discharge is computed with \FIP and \mbox{SparseLU} at $300$ steps/RF, starting from the uniform initial state and advancing for $1000$ RF cycles. Figure~\ref{fig:v02-baseline-fields} shows the time-weighted fields over the final complete RF cycle. The electron and the ion densities are concentrated between the electrodes, with both the radial and the axial variations near the electrode edges. The electron temperature increases in the low-density sheath regions, whereas the potential is higher in the plasma bulk and decreases towards the electrodes and the outer radial wall. These distributions resolve the plasma bulk, sheaths and finite-electrode edge effects in the axisymmetric geometry.

Periodic convergence is monitored over the consecutive, non-overlapping intervals of $20$ RF cycles. Let $\overline q_i^{(c)}$ denote the time-weighted field in the active cell $i$ over the complete RF cycle $c$ and let $\Omega_a$ be the set of active cells. For each cycle, the scalar diagnostics are
\[
 \begin{aligned}
 \mathcal M^{(c)}=\bigl\{&
 \langle\overline n_e^{(c)}\rangle_V,
 \langle\overline T_e^{(c)}\rangle_V,
 \max_i\overline T_{e,i}^{(c)},
 \max_i\overline n_{e,i}^{(c)},\\
 &
 \max_i\overline n_{+,i}^{(c)},
 \langle\overline n_+^{(c)}\rangle_V,
 \sum_{i\in\Omega_a}V_i\overline n_{+,i}^{(c)}
 \bigr\},
 \end{aligned}
\]
where $\langle q\rangle_V=\sum_{i\in\Omega_a}V_iq_i/\sum_{i\in\Omega_a}V_i$ and the maxima are taken over the active cells. Each diagnostic is first evaluated for an individual cycle and then averaged over the $20$-cycle interval $\mathcal I_m$ as
\[
 M_j^{(m)}=\frac1{20}\sum_{c\in\mathcal I_m}M_j^{(c)},
 \qquad
 \Theta_i^{(m)}=\frac1{20}\sum_{c\in\mathcal I_m}\overline T_{e,i}^{(c)}.
\]
The scalar relative changes and the unweighted temperature-field change are
\begin{align}
 R_j^{(m)}&=
 \frac{|M_j^{(m)}-M_j^{(m-1)}|}
 {\max\{|M_j^{(m)}|,|M_j^{(m-1)}|,\delta\}},
 \label{eq:periodic-scalar-change}\\
 R_{T,\mathrm{prof}}^{(m)}&=
 \frac{\left[\sum_{i\in\Omega_a}(\Theta_i^{(m)}-\Theta_i^{(m-1)})^2\right]^{1/2}}
 {\max\left\{\left[\sum_{i\in\Omega_a}
 \max\{|\Theta_i^{(m)}|,|\Theta_i^{(m-1)}|\}^{2}\right]^{1/2},\delta\right\}},
 \label{eq:periodic-temperature-change}
\end{align}
where $\delta=10^{-30}$ is a numerical denominator floor in the units of the corresponding diagnostic. The overall measure is
\begin{equation}
 R_{\mathrm{main}}^{(m)}=
 \max\left\{\max_{1\leq j\leq7}R_j^{(m)},R_{T,\mathrm{prof}}^{(m)}\right\}.
 \label{eq:periodic-main}
\end{equation}

\begin{figure}
  \centering
  \includegraphics[width=0.94\linewidth]{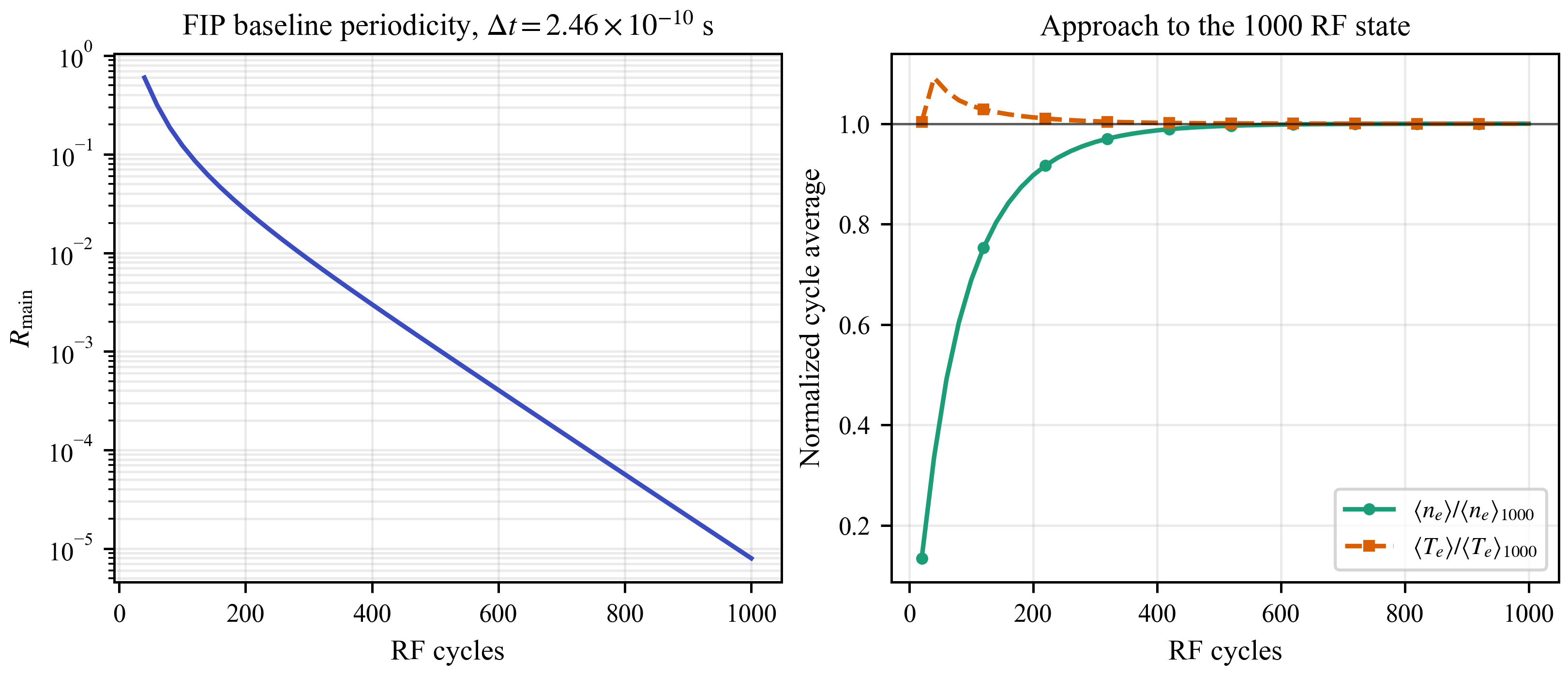}
  \caption{Evolution of the \FIP baseline computation at $300$ steps/RF. Left: maximum relative change in the monitored diagnostics between the consecutive, non-overlapping $20$-RF intervals. Right: time-averaged $n_e$ and $T_e$ diagnostics over these intervals, normalized by their values in the final interval ending at $1000$ RF cycles}
  \label{fig:v02-baseline-evolution}
\end{figure}

Figure~\ref{fig:v02-baseline-evolution} shows the temporal development of the baseline discharge. The right panel presents the time-averaged $n_e$ and $T_e$ diagnostics over the $20$-RF intervals, normalized by their values in the final interval ending at $1000$ RF cycles. The electron density increases as the discharge develops, while the electron temperature undergoes its main adjustment during the initial transient. The subsequent decrease in $R_{\mathrm{main}}$ reaches $7.96\times10^{-6}$ over the final interval, indicating that the baseline computation has approached a periodic state.

\begin{figure}
  \centering
  \includegraphics[width=0.94\linewidth]{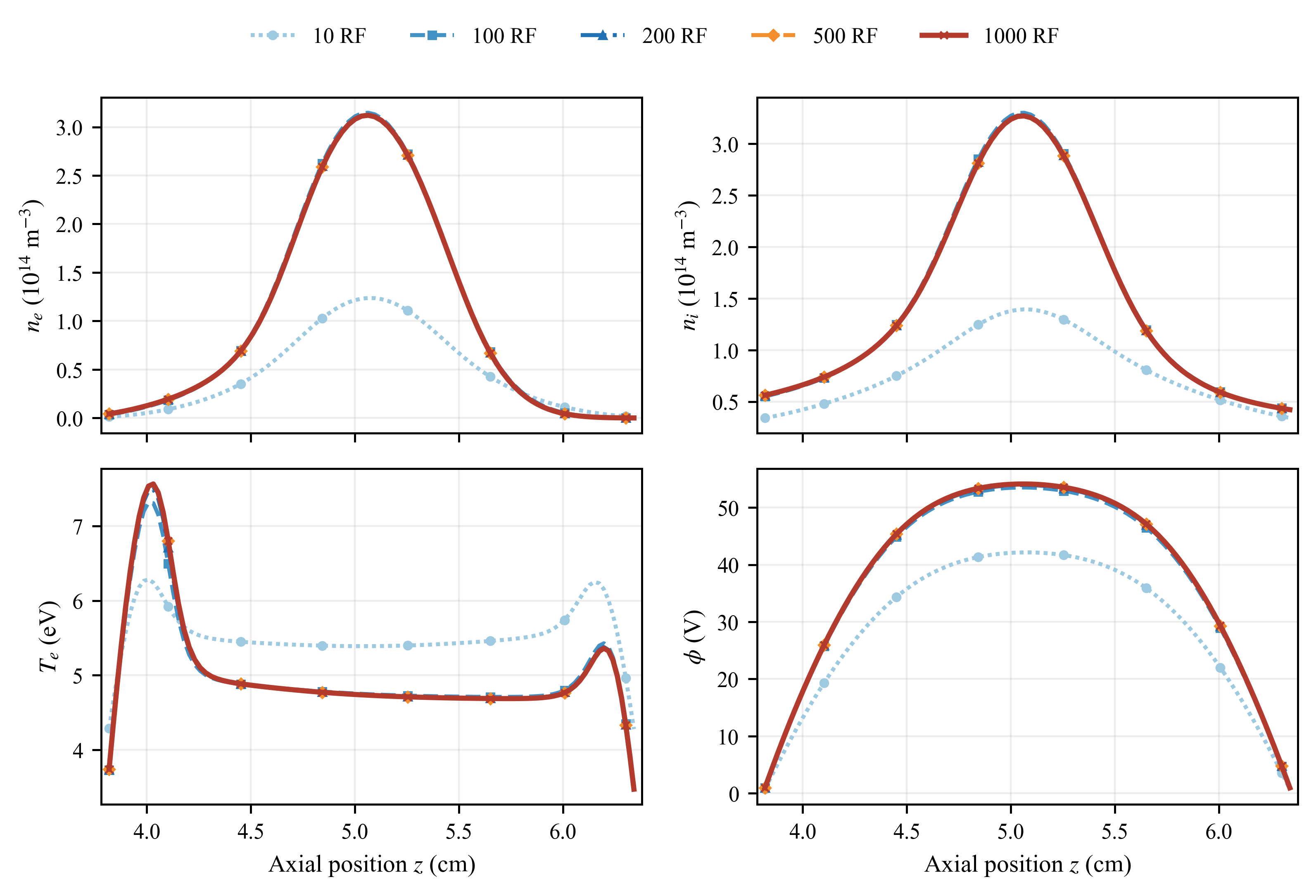}
  \caption{Axial profiles time-weighted over the complete RF cycles ending at $10$, $100$, $200$, $500$ and $1000$ RF cycles with \FIP at $300$ steps/RF}
  \label{fig:v02-baseline-profile-milestones}
\end{figure}

The axial profiles in Figure~\ref{fig:v02-baseline-profile-milestones} provide a spatial view of the same evolution. Each profile is time-weighted over the complete RF cycle ending at $10$, $100$, $200$, $500$ or $1000$ RF cycles. The density and potential profiles change substantially during the first $100$ RF cycles, while later changes become progressively smaller. By $500$ RF cycles, all four profiles are close to those at $1000$ RF cycles, consistent with the decreasing variation in Figure~\ref{fig:v02-baseline-evolution}. Therefore, the comparison of the schemes below uses the fields at $1000$ RF cycles as a common duration of the simulation.

\subsubsection{Temporal resolution and the numerical behavior}
The study of the temporal resolution compares the field differences at the resolutions used for the computations of the discharge, followed by the completion and the numerical corrections at much coarser resolutions.

For $q \in \{\phi,n_e,n_+,T_e\}$, the axisymmetric volume-weighted relative field difference is defined as
\begin{equation}
  E_q(N_{\mathrm{RF}})
  =
  \sqrt{
    \frac{
      \sum_i w_i
      \left[
        \overline{q}_i(N_{\mathrm{RF}})
        -
        \overline{q}_i(N_{\mathrm{RF,fine}})
      \right]^2
    }{
      \sum_i w_i
      \overline{q}_i(N_{\mathrm{RF,fine}})^2
    }
  },
  \label{eq:equation}
\end{equation}
where $w_i$ is the axisymmetric cell volume and $\overline{q}_i$ is the time-weighted average over the final complete RF cycle. Here, $N_{\mathrm{RF,fine}}$ denotes the finest available temporal resolution for the same scheme. The resulting differences measure the temporal sensitivity relative to this same-scheme reference. A tested resolution satisfies the field-difference criterion when the maximum of the four values of $E_q$ does not exceed $5\%$.

Table~\ref{tab:v02-dt-errors} reports the results. Both implicit schemes satisfy the criterion at every tested resolution from $150$ to $600$ steps/RF. At $150$ steps/RF, the largest differences relative to $600$ steps/RF are $1.285\%$ for \FIP and $1.043\%$ for \FIPSGEFC, both occurring in $n_e$. Thus, $150$ steps/RF is the coarsest tested implicit resolution satisfying the criterion. For \FEPL, the maximum difference at $16{,}384$ steps/RF is approximately $0.0071\%$ relative to $32{,}768$ steps/RF. At $8192$ steps/RF, however, the difference of $T_{e}$ rises to $67.610\%$, exceeding the criterion.

\begin{table}
  \centering
  \caption{Axisymmetric volume-weighted differences of the final-cycle time-weighted fields from the finest available resolution of the same scheme. Field differences are given in percent with
  $f_{\mathrm{RF}}=13.56~\mathrm{MHz}$}
  \label{tab:v02-dt-errors}
  \scriptsize
  \setlength{\tabcolsep}{3.0pt}
  \renewcommand{\arraystretch}{1.08}
  \begin{tabular}{@{}lrcrrrrl@{}}
    \toprule
    Scheme & Steps/RF & $\Delta t$ (s)
      & $E_{\phi}$ & $E_{n_e}$ & $E_{n_+}$ & $E_{T_e}$ & Assessment \\
    \midrule
    \FIP
      & 150 & $4.9164\times10^{-10}$
      & 0.171 & 1.285 & 1.280 & 0.157 & $\leq5\%$ \\
      & 192 & $3.8410\times10^{-10}$
      & 0.117 & 0.977 & 0.972 & 0.114 & $\leq5\%$ \\
      & 240 & $3.0728\times10^{-10}$
      & 0.084 & 0.727 & 0.722 & 0.082 & $\leq5\%$ \\
      & 300 & $2.4582\times10^{-10}$
      & 0.059 & 0.506 & 0.503 & 0.055 & $\leq5\%$ \\
      & 600 & $1.2291\times10^{-10}$
      & -- & -- & -- & -- & Reference \\
    \midrule
    \FIPSGEFC
      & 150 & $4.9164\times10^{-10}$
      & 0.205 & 1.043 & 0.995 & 0.323 & $\leq5\%$ \\
      & 192 & $3.8410\times10^{-10}$
      & 0.145 & 0.739 & 0.705 & 0.231 & $\leq5\%$ \\
      & 240 & $3.0728\times10^{-10}$
      & 0.103 & 0.522 & 0.498 & 0.165 & $\leq5\%$ \\
      & 300 & $2.4582\times10^{-10}$
      & 0.069 & 0.349 & 0.333 & 0.110 & $\leq5\%$ \\
      & 600 & $1.2291\times10^{-10}$
      & -- & -- & -- & -- & Reference \\
    \midrule
    \FEPL
      & $8192$ & $9.0022\times10^{-12}$
      & 0.614 & 5.137 & 4.967 & 67.610 & $>5\%$ \\
      & $16{,}384$ & $4.5011\times10^{-12}$
      & 0.00153 & 0.00707 & 0.00674 & 0.00081 & $\leq5\%$ \\
      & $32{,}768$ & $2.2506\times10^{-12}$
      & -- & -- & -- & -- & Reference \\
    \bottomrule
  \end{tabular}

  \medskip
  \begin{minipage}{\linewidth}
    \scriptsize
    For \FEPL at $16{,}384$ and $32{,}768$ steps/RF, the recorded electron-energy-floor activation counts are $5{,}607{,}043$ and $11{,}213{,}092$, respectively. The corresponding fractions of the
    active-cell updates are $7.40106\times10^{-5}$ and
    $7.40042\times10^{-5}$. The cumulative added energies are $3.67681\times10^{-10}$ and $3.67758\times10^{-10}~\mathrm{J}$.
  \end{minipage}
\end{table}

\begin{figure}
  \centering
  \includegraphics[width=\linewidth]{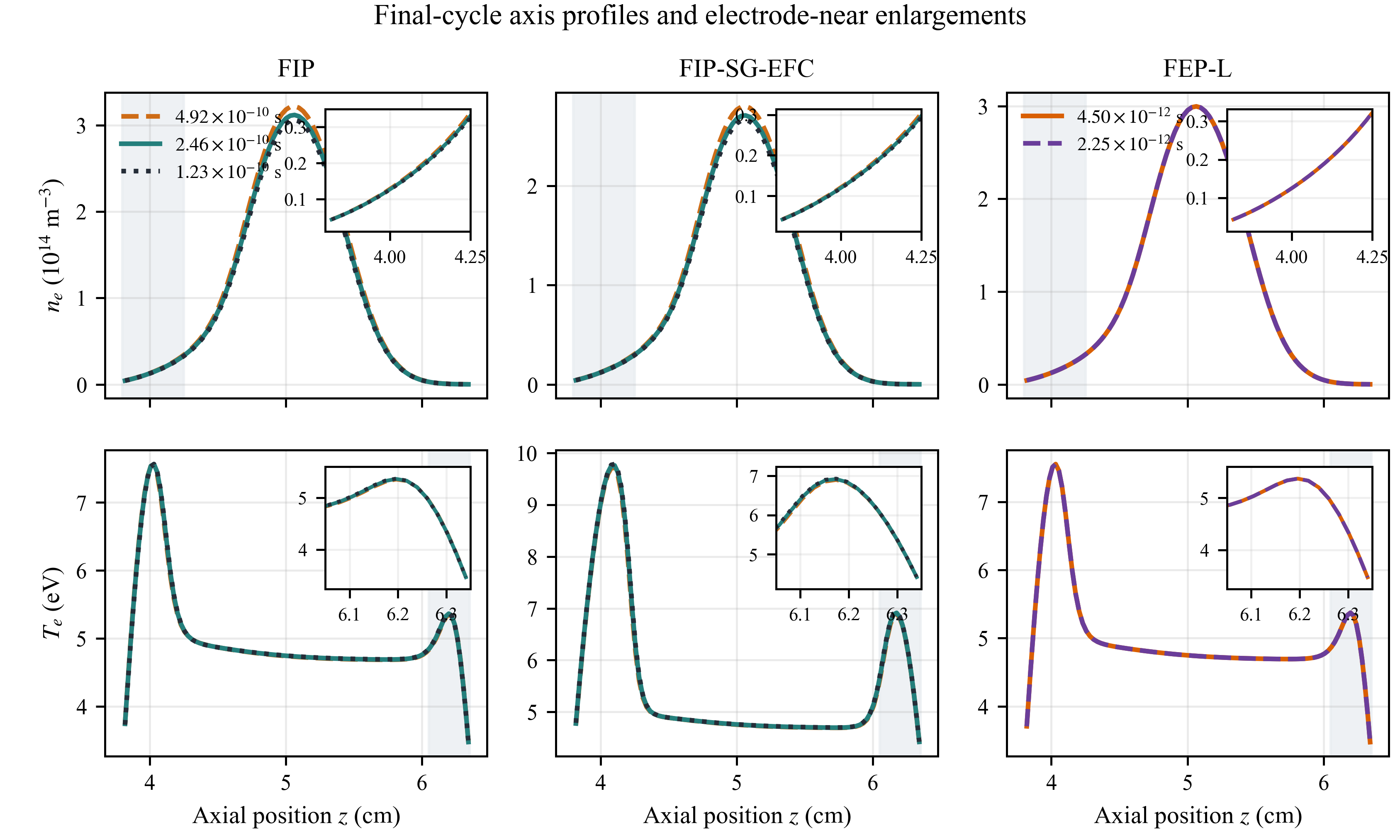}
  \caption{Axial profiles of $n_e$ and $T_e$ at different temporal resolutions, time-weighted over the final complete RF cycle at $1000$ RF cycles. Enlarged regions show $n_e$ near the lower electrode
  and $T_e$ near the upper electrode}
  \label{fig:v02-implicit-dt-profiles}
\end{figure}

The axial profiles in Figure~\ref{fig:v02-implicit-dt-profiles} show where the temporal differences occur. The \FEPL profiles at $16{,}384$ and $32{,}768$ steps/RF nearly overlap. For both implicit schemes, the profiles at $300$ and $600$ steps/RF also overlap in the bulk nearly, with their differences concentrated in the high-gradient sheath regions. At $150$ steps/RF, differences are also visible near the peaks of $n_e$ and $T_e$. Therefore, the enlarged regions near the electrodes supplement the global field differences in Table~\ref{tab:v02-dt-errors}.

\begin{figure}
  \centering
  \includegraphics[width=\linewidth]{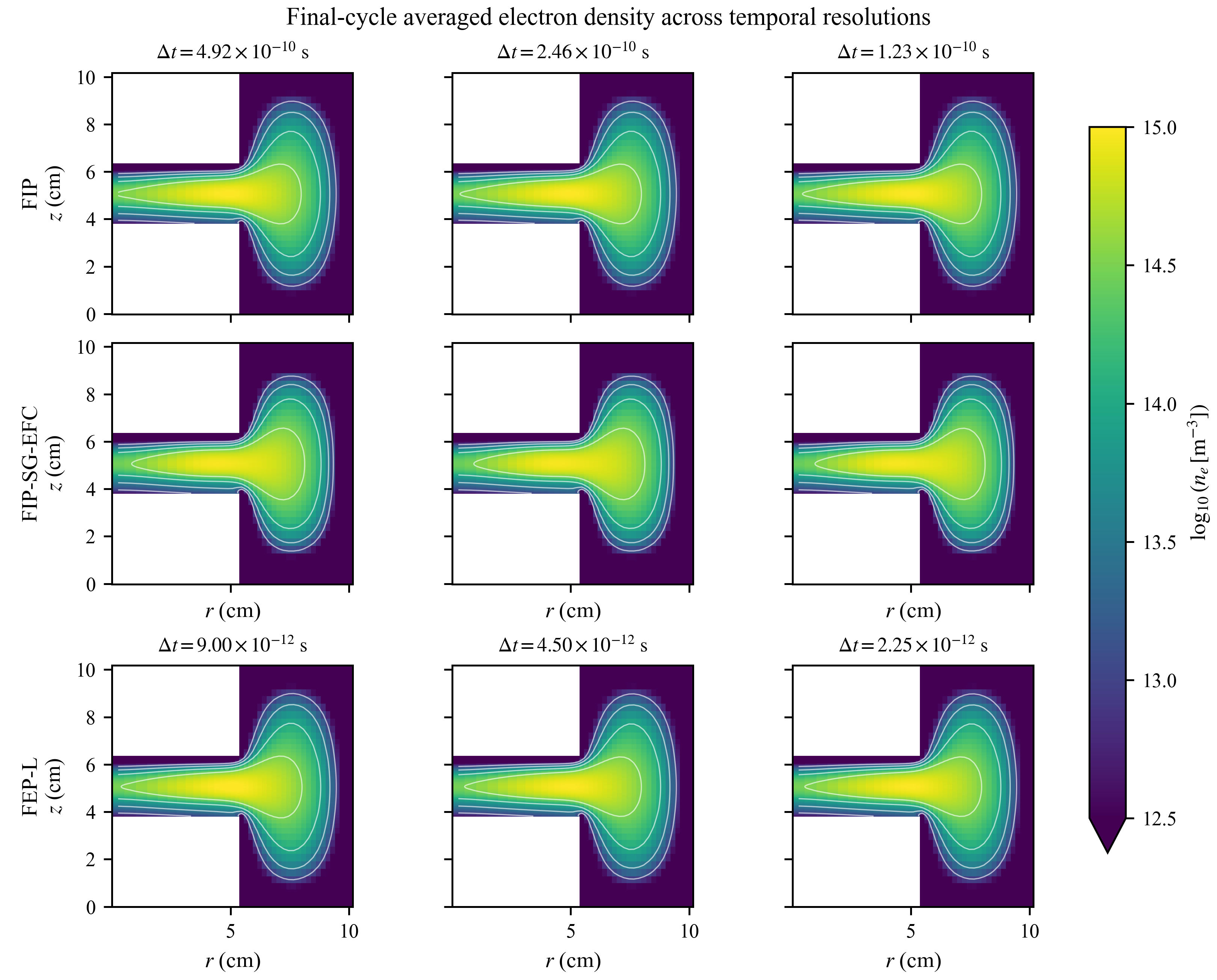}
  \caption{$n_{e}$ at different temporal resolutions,
  time-weighted over the final complete RF cycle at $1000$ RF cycles. The \FEPL result at $8192$ steps/RF does not satisfy the $5\%$ field-difference criterion}
  \label{fig:v02-implicit-dt-contours}
\end{figure}

Figure~\ref{fig:v02-implicit-dt-contours} shows broadly similar structures of $n_{e}$ across the tested resolutions. This similarity in the overall spatial distribution does not exclude local or field-dependent differences. In particular, the result of \FEPL at $8192$ steps/RF does not satisfy the $5\%$ criterion because of its large difference in $T_{e}$, despite retaining a similar overall density structure.

Numerical corrections provide a separate measure of the schemes' behavior. At two finer resolutions of \FEPL, approximately $7.40\times10^{-5}$ of the active-cell updates trigger the electron-energy floor, with a cumulative added energy of approximately $3.68\times10^{-10}~\mathrm{J}$. Doubling the number of steps approximately doubles the activation count, while the activation fraction and cumulative added energy remain nearly unchanged. Across the tested implicit resolutions, the corresponding activation fraction is approximately $1.23\times10^{-4}$ for \FIP, whereas \FIPSGEFC records no electron-energy-floor correction. The statistics of the correction complement the field differences by quantifying the numerical adjustments during the time advancement.

A separate $100$-RF computation examines two implicit schemes at much coarser resolutions. Table~\ref{tab:v02-implicit-large-dt} reports the completion and the fraction of the active-cell updates triggering a numerical correction. At $8$ steps/RF, both schemes complete the prescribed interval, with the correction fractions of $1.65\%$ for \FIP and $3.81\%$ for \FIPSGEFC. At $4$ steps/RF, \FIPSGEFC terminates at the second time step because the electron energy leaves the prescribed admissible range. \FIP completes the interval, but its correction fraction increases to $10.21\%$. At $2$ steps/RF, the correction fraction of \FIP reaches $61.86\%$ with $R_{\mathrm{main}}=0.881$. Therefore, the completion at these coarse resolutions is accompanied by the substantial numerical correction and, in the latter case, the large remaining temporal variation. This coarse-resolution comparison uses the completion, correction fractions and $R_{\mathrm{main}}$ to characterize the numerical behavior over $100$ RF cycles.

\begin{table}
  \centering
  \caption{Numerical behavior of the implicit schemes over $100$ RF cycles at coarse temporal resolutions;
  $f_{\mathrm{RF}}=13.56~\mathrm{MHz}$}
  \label{tab:v02-implicit-large-dt}
  \small
  \setlength{\tabcolsep}{3pt}
  \begin{tabularx}{\linewidth}{@{}lr c X r@{}}
    \toprule
    Scheme & Steps/RF & $\Delta t$ (s)
      & Outcome & Correction fraction (\%) \\
    \midrule
    \FIP
      & 8 & $9.2183\times10^{-9}$
      & Completed & 1.65 \\
    \FIP
      & 4 & $1.8437\times10^{-8}$
      & Completed & 10.21 \\
    \FIP
      & 2 & $3.6873\times10^{-8}$
      & Completed & 61.86 \\
    \FIPSGEFC
      & 8 & $9.2183\times10^{-9}$
      & Completed & 3.81 \\
    \FIPSGEFC
      & 4 & $1.8437\times10^{-8}$
      & Electron-energy admissibility failure at step 2 & -- \\
    \bottomrule
  \end{tabularx}
\end{table}

\subsubsection{Plasma fields and the computational cost}
\begin{figure}
  \centering
  \includegraphics[width=0.98\linewidth]{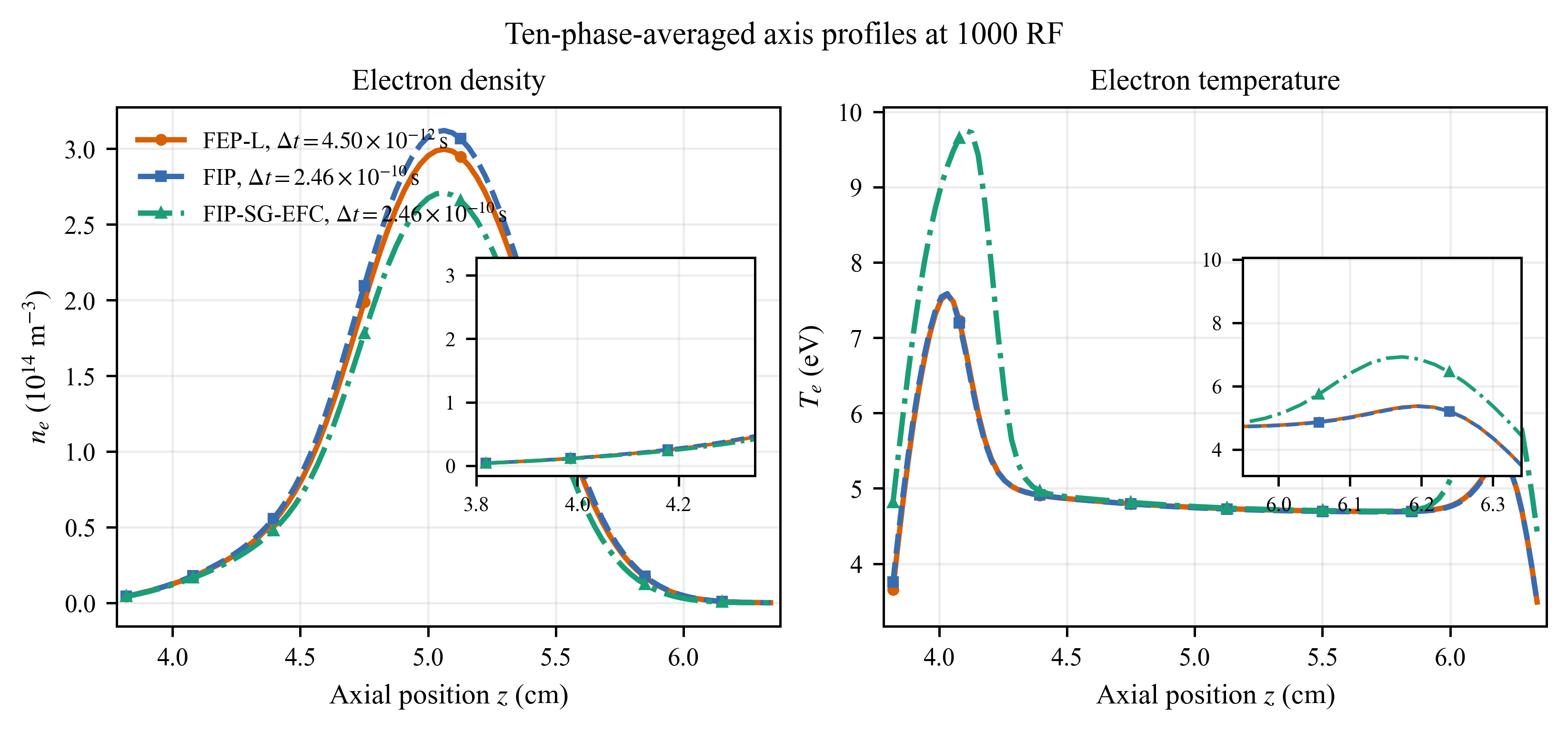}
  \caption{Ten-phase-averaged axial profiles of $n_e$ and $T_e$ from the final RF cycle at $1000$ RF cycles. \FEPL uses $16{,}384$ steps/RF, while
  \FIP and \FIPSGEFC use $300$ steps/RF}
  \label{fig:v02-rf1000-profiles}
\end{figure}

\begin{figure}
  \centering
  \includegraphics[width=0.94\linewidth]{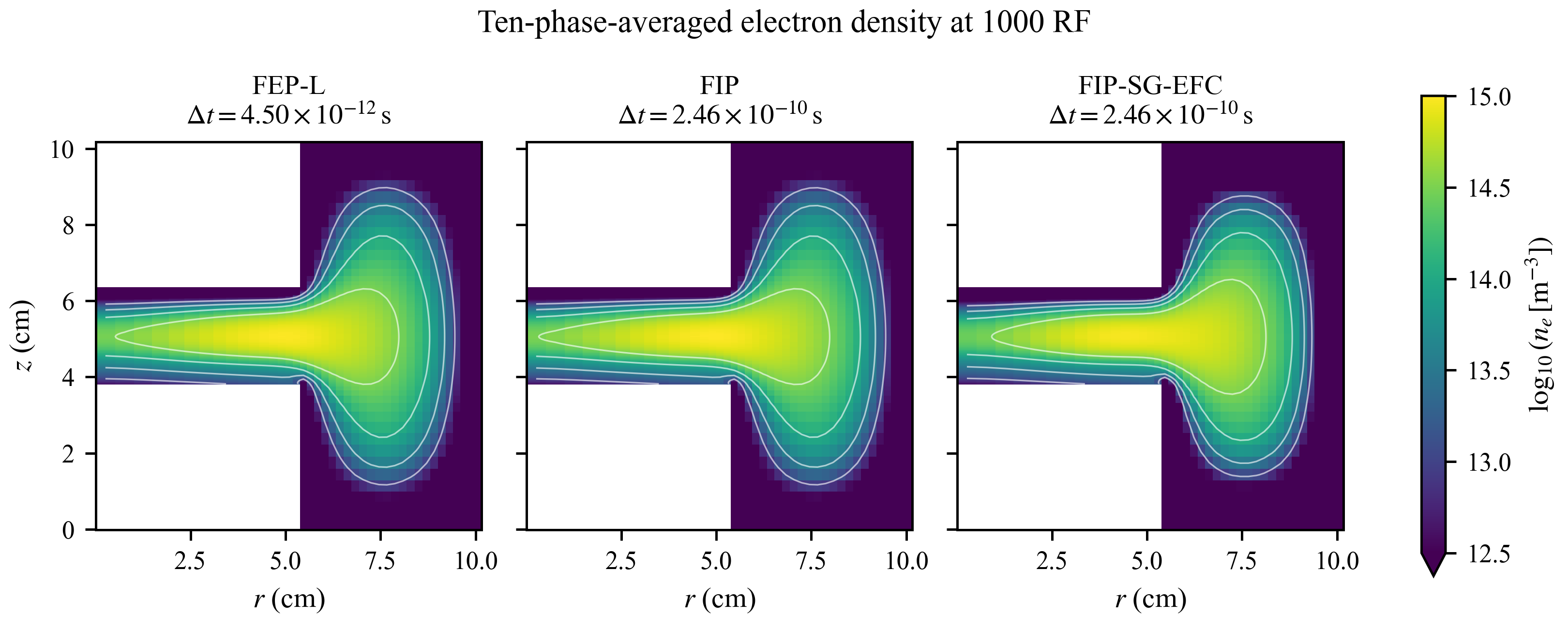}
  \caption{Ten-phase-averaged $n_{e}$ from the final RF cycle at $1000$ RF cycles, using $16{,}384$ steps/RF for \FEPL while $300$ steps/RF for \FIP and \FIPSGEFC}
  \label{fig:v02-rf1000-contours}
\end{figure}

The comparison of the plasma fields uses $16{,}384$ steps/RF for \FEPL and $300$ steps/RF for both implicit schemes. All three configurations satisfy the field-difference criterion in Table~\ref{tab:v02-dt-errors}. Figures~\ref{fig:v02-rf1000-profiles} and \ref{fig:v02-rf1000-contours} compare the fields after $1000$ RF cycles. For these two figures, the fields are averaged over ten equally spaced phase samples from the final RF cycle as
\[
  \overline{q}_{10}
  = \frac{1}{10}\sum_{k=1}^{10}q(t_k).
\]
This ten-phase average is distinct from the full-cycle time-weighted averages used in the temporal-resolution study.

All three schemes produce similar bulk structures of $n_{e}$. The axial profiles show a higher sheath peak in $T_e$ for \FIPSGEFC. These field differences reflect the combined effects of the time advancement, particle fluxes and the electron-energy treatment.

\begin{figure}
  \centering
  \includegraphics[width=0.68\linewidth]{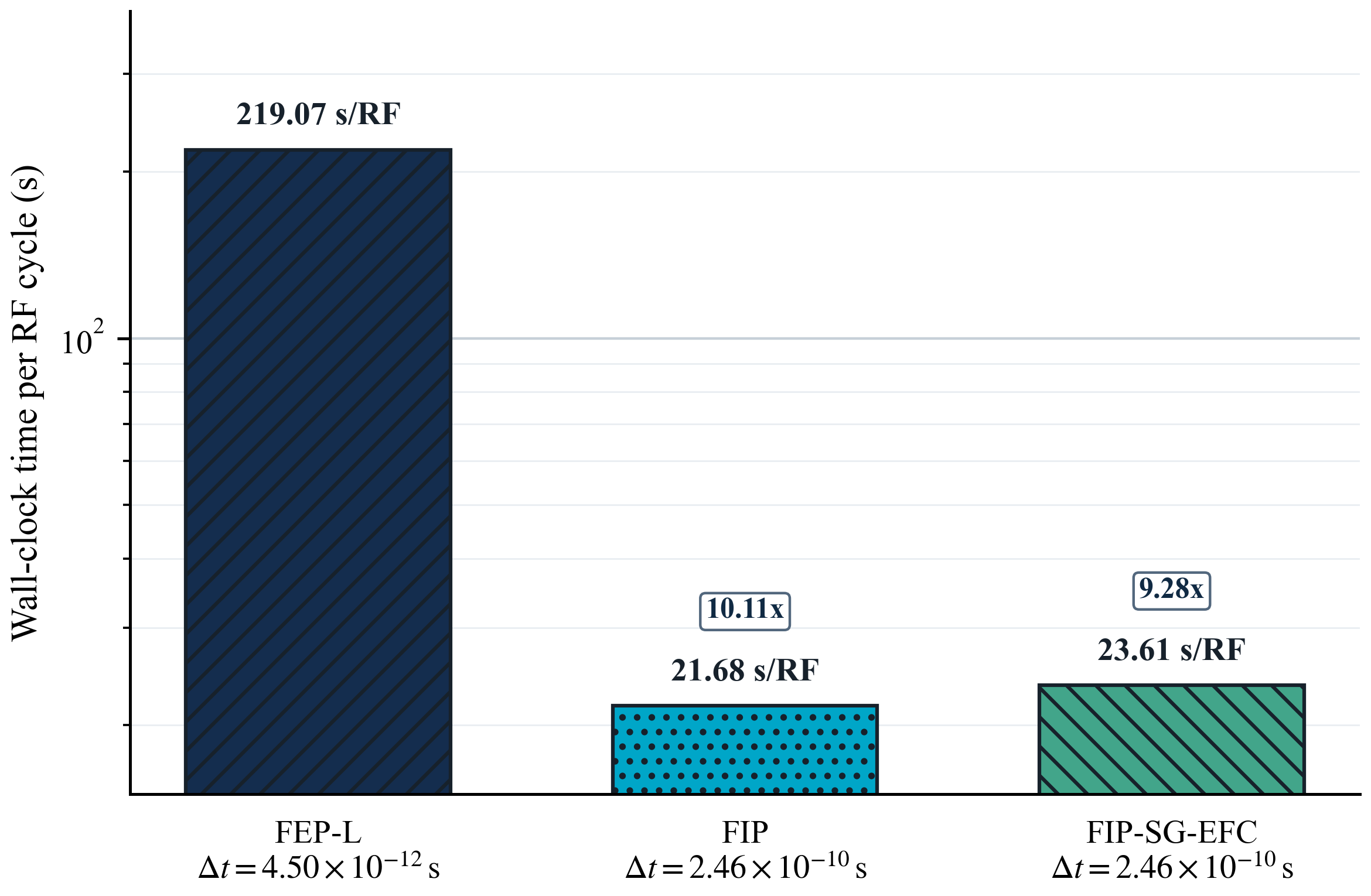}
  \caption{Wall-clock time per RF cycle from one $10$-RF measurement of each scheme on the same compute node and one fixed physical CPU core. \FEPL uses $16{,}384$ steps/RF and starts from its solution at
  $100$ RF cycles. \FIP and \FIPSGEFC use $300$ steps/RF and start from their respective solutions at $1000$ RF cycles}
  \label{fig:v02-rf100-runtime}
\end{figure}

Figure~\ref{fig:v02-rf100-runtime} compares the computational cost at these temporal resolutions. Each scheme is measured once over $10$ RF cycles on the same compute node, using one fixed physical CPU core and the same thread configuration. The \FEPL measurement begins from its own solution at the end of $100$ RF cycles, whereas the \FIP and \FIPSGEFC measurements begin from their respective solutions at the end of $1000$ RF cycles. The measured times are $219.07$, $21.68$ and $23.61~\mathrm{s/RF}$ for \FEPL, \FIP and \FIPSGEFC, respectively. Therefore, two implicit schemes require approximately $1/10.11$ and $1/9.28$ of the \FEPL time per RF cycle. They advance each RF cycle in $300$ steps, compared with $16{,}384$ steps for \FEPL. Although an implicit step has a higher average cost, the smaller number of steps reduces the total cost per RF cycle. During the timed intervals, \FEPL and \FIP record $55{,}744$ and $1760$ electron-energy-floor corrections, respectively, whereas \FIPSGEFC records none. The timings represent single measurements from the scheme-specific states and the starting cycles specified above.

\subsection{Influence of the linear solvers on the plasma fields}
\label{sec:exp-solver-accuracy}
This subsection compares the plasma fields obtained with \mbox{SparseLU}, ILU-GMRES and ILU-sGMRES, examining the influence of the linear stopping criterion on their differences. All three
computations use \FIPSGEFC and start from the same state at the end of $1000$ RF cycles, continuing for $20$ RF cycles at $300$ steps/RF. Both iterative solvers use the same ILU preconditioner and a dimension of the restart with $d=50$. The local window for the orthogonalization of sGMRES is $k=4$.

The iterative solvers use the stopping criterion
\[
  \eta =
  \frac{\lVert A\hat{x}-b\rVert_2}
       {\max(1,\lVert b\rVert_2)}
  \leq 10^{-10},
\]
where $\hat{x}$ is the approximate solution. This criterion controls the relative residual when $\lVert b\rVert_2\geq1$ and the absolute residual when $\lVert b\rVert_2<1$. All three computations complete the prescribed $20$ RF cycles. The maximum recorded values of $\eta$ are $1.53\times10^{-15}$, $9.89\times10^{-11}$ and $9.89\times10^{-11}$ for \mbox{SparseLU}, ILU-GMRES and ILU-sGMRES,
respectively.

Table~\ref{tab:v02-solver-errors} compares the ten-phase-averaged fields from the final RF cycle, using the axisymmetric volume weighting in \eqref{eq:equation}. For each comparison, the second
solver provides the reference field. The differences between ILU-sGMRES and ILU-GMRES are below $0.2\%$ for all four fields, with the largest difference occurring in $n_e$ at $0.1935\%$. Relative to \mbox{SparseLU}, however, both iterative solvers show the differences of $n_{e}$ and $n_{+}$ at approximately
$4.2$--$4.5\%$, while the differences of $\phi$ and $T_{e}$ are smaller. Thus, replacing ILU-GMRES with ILU-sGMRES has a small effect on the computed fields under these settings, although both iterative solvers exhibit a common density discrepancy relative to the direct solver.

\begin{table}
  \centering
  \caption{Axisymmetric volume-weighted differences in the ten-phase-averaged fields after $20$ RF cycles with \FIPSGEFC at $300$ steps/RF, starting from the same state at $1000$ RF cycles. Values are given in percent and the second solver in each comparison provides the reference field}
  \label{tab:v02-solver-errors}
  \small
  \renewcommand{\arraystretch}{1.12}
  \begin{tabular}{@{}lrrrrr@{}}
    \toprule
    Comparison
      & $E_{\phi}$ & $E_{n_e}$ & $E_{n_+}$ & $E_{T_e}$ & Maximum \\
    \midrule
    GMRES--\mbox{SparseLU}
      & 0.692 & 4.259 & 4.184 & 1.487 & 4.259 \\
    sGMRES--\mbox{SparseLU}
      & 0.696 & 4.454 & 4.371 & 1.506 & 4.454 \\
    sGMRES--GMRES
      & 0.0089 & 0.1935 & 0.1861 & 0.0382 & 0.1935 \\
    \bottomrule
  \end{tabular}
\end{table}

\begin{figure}
  \centering
  \includegraphics[width=\linewidth]{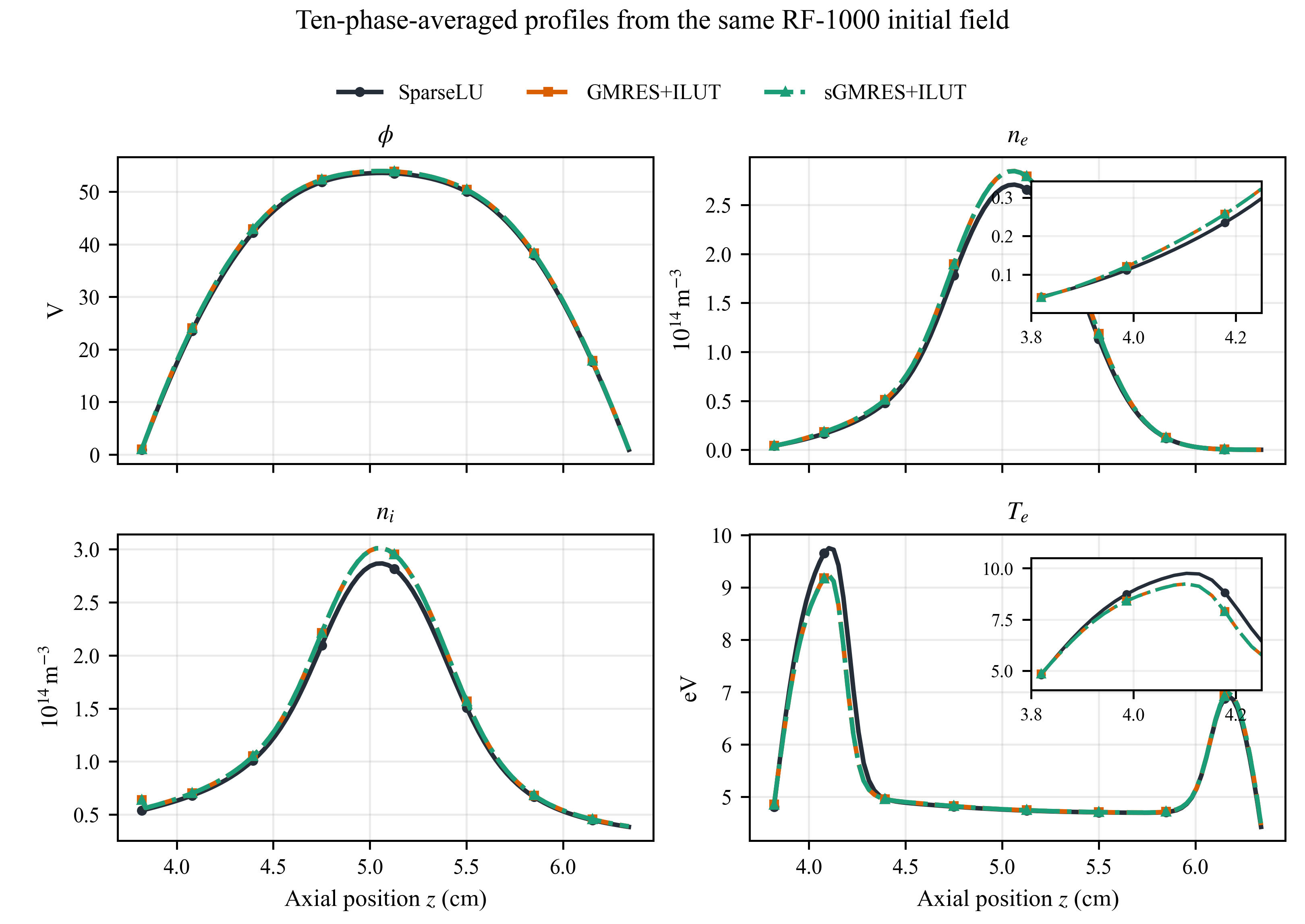}
  \caption{Axial profiles obtained with \mbox{SparseLU}, ILU-GMRES and ILU-sGMRES after $20$ RF cycles at $300$ steps/RF, starting from the same state. Each profile is the average of ten equally spaced phase samples from the final RF cycle}
  \label{fig:v02-solver-profiles}
\end{figure}

The axial profiles in Figure~\ref{fig:v02-solver-profiles} show similar spatial structures for the three solvers. Their differences are most apparent near the peaks of $n_{e}$ and $n_{+}$ and
in $T_{e}$ near the electrodes. During the $20$-RF computation, ILU-GMRES and ILU-sGMRES record $1197$ and
$1196$ density-floor corrections, respectively, whereas
\mbox{SparseLU} records none. No other scalar-floor corrections are recorded in any of three computations.

To determine whether the density-floor corrections initiate the field differences, an additional one-RF computation from the same initial state is examined. The first difference already appears in the first Poisson solve. At this step, the matrix $A$, RHS $b$ and the initial guess are identical for the two iterative solvers with
\[
  \lVert b\rVert_2=2.5381\times10^{-11},
  \qquad
  \lVert r_0\rVert_2=5.5152\times10^{-11},
\]
where $r_0$ is the residual of the initial guess. Since
$\lVert b\rVert_2<1$, the stopping criterion applies the absolute threshold $10^{-10}$. Therefore, both iterative solvers accept the initial guess without an iteration, although
\[
  \frac{\lVert r_0\rVert_2}{\lVert b\rVert_2}=2.173.
\]
After the first complete CCP update, the volume-weighted differences from \mbox{SparseLU} are already $0.584\%$ in $\phi$ and $0.0183\%$ in $n_e$. The first electron-density-floor correction occurs only at step $241$. Therefore, the floor correction is not the origin of the field difference in this computation. Then, the same saved Poisson system is solved using
\[
  \frac{\lVert A\hat{x}-b\rVert_2}{\lVert b\rVert_2}
  \leq10^{-10}.
\]
The resulting true relative residuals are
$1.3550\times10^{-11}$ for ILU-GMRES and
$2.5322\times10^{-11}$ for ILU-sGMRES, with unweighted relative $L_2$ solution-vector differences
from \mbox{SparseLU} of $2.25\times10^{-11}$ and
$2.79\times10^{-11}$, respectively. These differences are defined as
\[
 E_x^{\mathrm{Poisson}}=
 \frac{\lVert\hat{x}-x_{\mathrm{LU}}\rVert_2}
 {\max(\lVert x_{\mathrm{LU}}\rVert_2,10^{-300})},
\]
where $x_{\mathrm{LU}}$ is the solution using \mbox{SparseLU}. Applying the same check to the Poisson's system saved at step $241$ gives the same
qualitative result. These results identify acceptance of the initial guess under the absolute-residual branch in the Poisson solve as the earliest confirmed source of the discrepancy. Its contribution to the
density difference accumulated over $20$ RF cycles remains to be quantified.

\subsection{Computational efficiency of the linear solvers}
\label{sec:exp-solver-efficiency}
In this part, we examine how the computational benefit of ILU-sGMRES relative to ILU-GMRES varies with the dimension of the restart $d$. The dimension of the restart determines the maximum size of the Krylov
subspace before restarting. Increasing $d$ retains more information of the subspace but also increases the cost of the full orthogonalization in GMRES. With the local orthogonalization and the minimization of the sketched residual, the efficiency of sGMRES depends on the balance between the cost per iteration and the number of iterations required. Therefore, we compare $d=30$, $50$ and $60$ using the total runtime, iteration counts and the Krylov-stage timings.

The cluster benchmark uses $150$ steps/RF and advances each computation for $100$ RF cycles, giving $15{,}000$ time steps. This temporal resolution satisfies the field-difference criterion
in Section~\ref{sec:exp-schemes}. All computations run on the nodes equipped with Hygon C86 7285 32-core processors, using one process and one thread pinned to one physical CPU core. \mbox{SparseLU} and three restart configurations of each iterative solver are each run independently three times from the same initial field. The resulting $21$ runs are distributed
over $13$ nodes of the same processor type. All runs complete without a linear-solver failure and the maximum normalized residual $\eta$ defined in Section~\ref{sec:exp-solver-accuracy} does not exceed $10^{-10}$.

Table~\ref{tab:v02-solver-timing-100} reports the mean wall-clock time per RF cycle and the sample standard deviation of three runs. The time reduction of ILU-sGMRES time reduction is computed as
\[
  S_t =
  \frac{
    \overline{t}_{\mathrm{ILU-GMRES}}
    -\overline{t}_{\mathrm{ILU-sGMRES}}
  }{
    \overline{t}_{\mathrm{ILU-GMRES}}
  }
  \times100\%,
\]
where $\overline{t}$ is the mean wall-clock time per RF cycle for the corresponding configuration. A positive value indicates that ILU-sGMRES is faster. The reductions are computed from the independent group means without pairing runs by node.

\begin{table}
  \centering
  \caption{Total wall-clock time per RF cycle in the cluster benchmark over $100$ RF cycles at $150$ steps/RF. Values are the means and sample standard deviations of three independent single-core runs. Positive reductions indicate shorter runtimes with ILU-sGMRES}
  \label{tab:v02-solver-timing-100}
  \small
  \renewcommand{\arraystretch}{1.12}
  \begin{tabular}{@{}lrrr@{}}
    \toprule
    Solver & Restart $d$ & Wall time (s/RF)
      & sGMRES reduction (\%) \\
    \midrule
    \mbox{SparseLU} & --- & $13.306\pm0.609$ & --- \\
    \midrule
    ILU-GMRES & $30$ & $8.492\pm0.214$ & --- \\
    ILU-sGMRES & $30$ & $9.001\pm0.741$ & $-6.00$ \\
    \midrule
    ILU-GMRES & $50$ & $12.288\pm0.896$ & --- \\
    ILU-sGMRES & $50$ & $11.197\pm0.336$ & $8.88$ \\
    \midrule
    ILU-GMRES & $60$ & $14.759\pm0.240$ & --- \\
    ILU-sGMRES & $60$ & $12.535\pm0.214$ & $15.07$ \\
    \bottomrule
  \end{tabular}
\end{table}

The cluster results show that the runtime advantage of ILU-sGMRES depends on the dimension of the restart. When $d=30$, its mean runtime is $6.00\%$ higher than that of ILU-GMRES. When $d=50$ and $60$, it reduces the runtime by $8.88\%$ and $15.07\%$, respectively.
Nevertheless, the absolute runtime of both methods increases with larger $d$. The fastest tested configuration is ILU-GMRES with $d=30$ at $8.492\pm0.214~\mathrm{s/RF}$. Thus, the larger
relative benefit at larger $d$ does not correspond to a shorter overall runtime for this case. The iteration counts and the stage timings help explain this
variation. When $d=30$, the mean iteration count increases from $27.59$ per solve for ILU-GMRES to $30.29$ for ILU-sGMRES, while the Krylov-stage time increases by $9.20\%$. The additional iterations
come from the electron continuity and the electron energy equations for $n_{e}$ and $T_{e}$. Their mean iteration counts increase from $32.77$ to $36.75$ and from $31.61$ to $38.43$, respectively. The iteration counts for $n_{+}$ and $\phi$ remain unchanged. With this $d$, the additional iteration work offsets the potential saving from the local orthogonalization. When $d=50$ and $60$, these two methods have the same accumulated iteration counts, while ILU-sGMRES reduces the Krylov-stage time by $14.72\%$ and $21.53\%$, respectively. With $d$ growing, the full orthogonalization becomes more expensive in ILU-GMRES, making local orthogonalization more favorable. This is consistent with the observed Krylov-stage reductions. Matrix assembly, preconditioning and other plasma
computations also contribute to the total runtime, so the overall reductions of $8.88\%$ and $15.07\%$ are smaller than the corresponding Krylov-stage reductions.

An independent benchmark is performed on a laptop equipped with an Intel Core i5-10500H processor and $8$ GB of RAM. It also uses $150$ steps/RF and advances $100$ RF cycles. Each configuration is run once and Table~\ref{tab:v02-local-solver-timing} reports the resulting wall-clock time per RF cycle.

\begin{table}
  \centering
  \caption{Total wall-clock time per RF cycle in the local benchmark over $100$ RF cycles at $150$ steps/RF. Each configuration is measured once}
  \label{tab:v02-local-solver-timing}
  \small
  \renewcommand{\arraystretch}{1.12}
  \begin{tabular}{@{}lrrr@{}}
    \toprule
    Solver & Restart $d$ & Wall time (s/RF)
      & ILU-sGMRES reduction (\%) \\
    \midrule
    \mbox{SparseLU} & --- & $7.737$ & --- \\
    \midrule
    ILU-GMRES & $30$ & $5.323$ & --- \\
    ILU-sGMRES & $30$ & $4.943$ & $7.13$ \\
    \midrule
    ILU-GMRES & $50$ & $8.064$ & --- \\
    ILU-sGMRES & $50$ & $6.160$ & $23.62$ \\
    \midrule
    ILU-GMRES & $60$ & $9.957$ & --- \\
    ILU-sGMRES & $60$ & $7.430$ & $25.38$ \\
    \bottomrule
  \end{tabular}
\end{table}

In the local benchmark, ILU-sGMRES reduces the runtime by $7.13\%$, $23.62\%$ and $25.38\%$ at $d=30$, $50$ and $60$, respectively. Its relative benefit still increases with $d$ growing and the shortest runtime occurs at $d=30$, where ILU-sGMRES requires $4.943~\mathrm{s/RF}$. Therefore, both benchmarks show an increasing relative benefit for ILU-sGMRES with $d$ increasing, with the shortest runtime obtained at the smallest tested dimension of the restart. When $d=30$, ILU-sGMRES is faster in the local benchmark but slower
in the cluster benchmark, indicating that its practical benefit also depends on the hardware and the execution environment.

Table~\ref{tab:v02-local-solver-errors} reports the unweighted relative $L_2$ differences of the final-cycle ten-phase-averaged fields from \mbox{SparseLU} in the same local $100$-RF computation as
\[
 E_q^{\mathrm{local}}=100\%\,
 \frac{[\sum_{i\in\Omega_a}(\overline q_{10,i}-\overline q_{10,i}^{\mathrm{LU}})^2]^{1/2}}
 {[\sum_{i\in\Omega_a}(\overline q_{10,i}^{\mathrm{LU}})^2]^{1/2}}.
\]
The same active-cell set is used for all the configurations, including active cells adjacent to the boundaries and excluding solid or inactive cells. Instead, the comparison in Section~\ref{sec:exp-solver-accuracy} uses the volume-weighted differences over a $20$-RF computation.

\begin{table}
  \centering
  \caption{Unweighted relative $L_2$ field differences from \mbox{SparseLU} for the final-cycle ten-phase-averaged fields over the active cells in the local $100$-RF computed at $150$ steps/RF. Values are given in percent}
  \label{tab:v02-local-solver-errors}
  \small
  \begin{tabular}{@{}lcrrrr@{}}
    \toprule
    Solver & Restart $d$ & $n_e$ & $n_+$ & $T_e$ & $\phi$ \\
    \midrule
    \mbox{SparseLU} & --- & --- & --- & --- & --- \\
    \midrule
    ILU-GMRES & $30$ & $17.91$ & $17.22$ & $1.48$ & $3.37$ \\
    ILU-sGMRES & $30$ & $18.41$ & $17.70$ & $1.48$ & $3.44$ \\
    \midrule
    ILU-GMRES & $50$ & $9.48$ & $9.09$ & $1.77$ & $1.19$ \\
    ILU-sGMRES & $50$ & $9.65$ & $9.26$ & $1.76$ & $1.24$ \\
    \midrule
    ILU-GMRES & $60$ & $9.18$ & $8.80$ & $1.79$ & $1.08$ \\
    ILU-sGMRES & $60$ & $9.18$ & $8.81$ & $1.78$ & $1.10$ \\
    \bottomrule
  \end{tabular}
\end{table}

Increasing $d$ from $30$ to $50$ reduces the difference of $n_{e}$ from $17.91\%$ to $9.48\%$ for ILU-GMRES and from $18.41\%$ to $9.65\%$ for ILU-sGMRES, with a similar trend in $n_{+}$. Increasing $d$ further to $60$ produces smaller changes in the density differences. At each dimension of the restart, ILU-GMRES and ILU-sGMRES have similar field-difference
magnitudes relative to \mbox{SparseLU}. Both methods show decreasing differences in $n_{e}$, $n_{+}$ and $\phi$ as $d$ increasing, while the difference of $T_{e}$ varies only slightly.

\subsection{Performance across different operating conditions}
\label{sec:exp-robustness}
This subsection examines the performance of \FIPSGEFC combined with ILU-sGMRES under different applied voltages, gas pressures and driving frequencies. The assessment considers the persistence of the discharge persistence, convergence to the periodicity criterion and the termination when the reconstructed electron temperature reaches the prescribed upper limit. The operating conditions cover
\[
  V\in\{50,100,200\}~\mathrm{V},\qquad
  p\in\{0.05,0.5,2\}~\mathrm{Torr},
\]
\[
  f\in\{6.78,13.56,27.12\}~\mathrm{MHz},
\]
giving all $27$ combinations. Each condition uses $300$ steps/RF with $\Delta t=(300f)^{-1}$. The corresponding time steps at $6.78$, $13.56$ and $27.12~\mathrm{MHz}$ are $4.91642\times10^{-10}$, $2.45821\times10^{-10}$ and $1.22911\times10^{-10}~\mathrm{s}$, respectively.
ILU-sGMRES uses $d=50$, $k=4$, a sketching seed of $7$,
a maximum of $2000$ iterations per solve and the stopping tolerance $10^{-10}$ for $\eta$ defined in Section~\ref{sec:exp-solver-accuracy}. The ILU preconditioner is constructed using ILU with zero drop
tolerance and a fill factor of $1$.

The reduced coefficients of the transport are held fixed as the pressure varies. The neutral number density and the corresponding coefficients are computed as
\[
  N(p)=\frac{p}{k T_g},
\]
\[
  \mu_s(p)=\frac{(N\mu_s)_{\mathrm{ref}}}{N(p)},\qquad
  D_s(p)=\frac{(ND_s)_{\mathrm{ref}}}{N(p)},
\]
where $k$ is the Boltzmann constant. $T_g$ is the gas temperature and the subscript $\mathrm{ref}$ denotes the reference condition at $0.1~\mathrm{Torr}$. Relative to the reference values, the mobilities and diffusion coefficients at $0.05$, $0.5$ and
$2~\mathrm{Torr}$ are multiplied by $2$, $1/5$ and $1/20$, respectively. Therefore, the transport coefficients vary with pressure between different operating conditions but remain constant in the space and the time within each computation.

All the computations start from the same initial state and are scheduled to advance for $1000$ RF cycles. Cases that sustain a discharge but have not met the periodicity criterion are continued until
\[
  R_{\mathrm{main}}<5\times10^{-3},
\]
for three consecutive $20$-RF intervals, or until $2000$ RF cycles. For the continued computations, the $20$-RF intervals are accumulated anew from the continuation time. As defined in Section~\ref{sec:exp-schemes}, $R_{\mathrm{main}}$ is the maximum relative change among the monitored diagnostics between the adjacent, non-overlapping $20$-RF intervals.

Table~\ref{tab:v02-vpf-summary} summarizes the results.
In $27$ conditions, $25$ complete the computations, with  $21$ sustaining a discharge and four extinguish. Among $21$ sustained discharges, $17$ satisfy the periodicity criterion, while four have not satisfied it by $2000$ RF cycles. The persistence of the discharge and the extinction are classified from the
density histories and the final spatial fields. The remaining two computations terminate when the reconstructed $T_{e}$ reaches $0.999T_{e,\max}$, where $T_{e,\max}=200~\mathrm{eV}$. Neither termination is caused by a linear-solver failure. The four sustained cases that have not met the periodicity criterion occur at $(200~\mathrm{V},0.5~\mathrm{Torr})$ and
$(50~\mathrm{V},2~\mathrm{Torr})$, each at $13.56$ and
$27.12~\mathrm{MHz}$. Their linear solves complete normally, but $R_{\mathrm{main}}$ shows slow oscillations or approaches a plateau without meeting the criterion by $2000$ RF cycles. The two early terminations occur at $(200~\mathrm{V},0.05~\mathrm{Torr})$, at $13.56$ and
$27.12~\mathrm{MHz}$. Both terminate within the first RF cycle because the reconstructed $T_{e}$ reaches the
prescribed upper limit.

\begin{table}
  \centering
  \caption{Results of $27$ operating conditions. Cases that satisfy the periodicity criterion and sustained cases that have not met it are both included in the sustained discharge count}
  \label{tab:v02-vpf-summary}
  \small
  \renewcommand{\arraystretch}{1.12}
  \begin{tabularx}{\linewidth}{@{}>{\raggedright\arraybackslash}Xr@{}}
    \toprule
    Assessment & Number of conditions \\
    \midrule
    Completed computation & $25/27$ \\
    Sustained discharge & $21/27$ \\
    Periodicity criterion satisfied & $17/27$ \\
    Sustained but periodicity criterion not met by $2000$ RF & $4/27$ \\
    Extinguished discharge & $4/27$ \\
    Terminated at the upper limit of $T_{e}$
      & $2/27$ \\
    \bottomrule
  \end{tabularx}
\end{table}

\begin{figure}
  \centering
  \includegraphics[width=\linewidth]{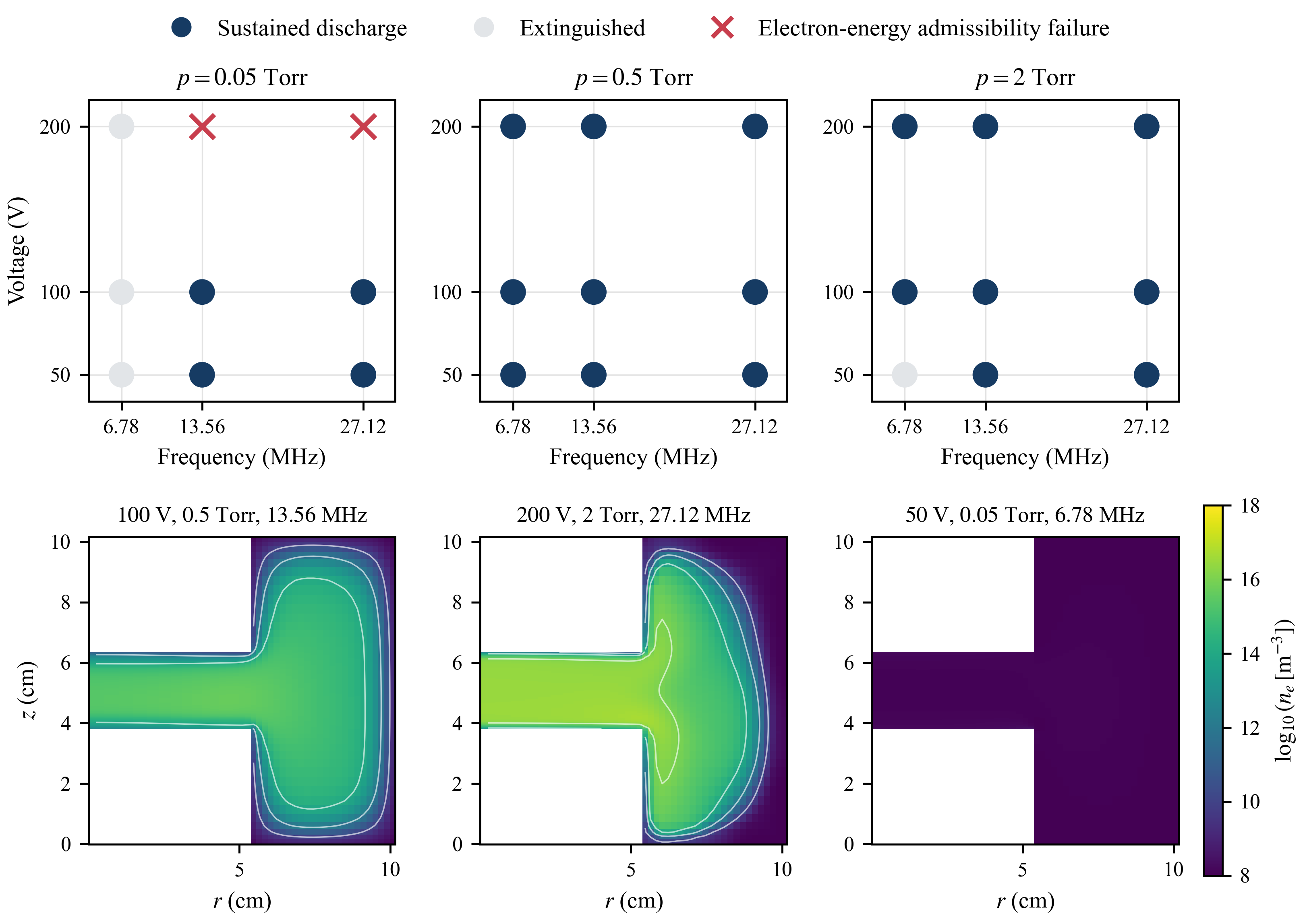}
  \caption{Results for the $27$ voltage-pressure-frequency (v-p-f) conditions and representativ fields of $n_{e}$. In the upper panels, blue circles denote sustained discharges: $17$ satisfy the periodicity criterion, while four have not
  satisfied it by $2000$ RF cycles. Gray circles denote
  the extinguished discharges and red crosses denote the termination when the reconstructed $T_{e}$ reaches the prescribed upper limit. The lower panels show the time-weighted fields over the complete RF cycles ending at $1000$, $1420$ and $1000$ RF
  cycles, respectively. The extinguished representative
  field is close to the prescribed density floor}
  \label{fig:v02-vpf-results}
\end{figure}

The upper panels of Figure~\ref{fig:v02-vpf-results} show the distribution of these outcomes across the voltage-pressure-frequency (v-p-f) combinations. Extinction occurs mainly at low pressure and low frequency. At $0.05~\mathrm{Torr}$, some cases sustain a discharge as the frequency increases, whereas the two higher-frequency cases at $200~\mathrm{V}$ terminate because the reconstructed $T_{e}$ reaches the prescribed upper limit. The lower panels show the representative fields of $n_{e}$. The middle case, at $200~\mathrm{V}$, $2~\mathrm{Torr}$ and
$27.12~\mathrm{MHz}$, has not met the periodicity criterion at $1000$ RF cycles. It is continued to $1420$ RF cycles, when it satisfies the criterion for three consecutive $20$-RF intervals for the first time. The other two representative fields are shown at $1000$ RF cycles. Each field is time-weighted over the corresponding final complete RF cycle. The sustained discharges retain a well-defined plasma bulk, whereas $n_{e}$ in the extinguished case is several orders of magnitude lower and approaches the
prescribed density floor.

\section{Conclusions}
\label{sec:conclusions}
This work presents a framework of the fluid simulation of CCP-2D GEC on a structured, nonuniform cylindrical mesh. A semi-implicit Poisson treatment based on the Scharfetter-Gummel (SG) fluxes is combined with the implicit SG discretization of the continuity and the electron energy equations, with the comparison with the explicit and the implicit schemes using the conventional drift-diffusion fluxes. Tests of the temporal resolution show that, at $150$ steps per RF cycle, \FIP and \FIPSGEFC yield maximum relative differences in the final-cycle-averaged fields of $1.285\%$ and $1.043\%$, respectively, compared with their corresponding results with $600$ steps per RF cycle as the reference.

For the resulting sparse linear systems in the simulation, ILU-sGMRES is employed to improve the computational efficiency by reducing the cost of the Arnoldi orthogonalization. In the cluster benchmark, ILU-sGMRES reduces the end-to-end wall-clock time relative to ILU-GMRES by $8.88\%$ and $15.07\%$ with the dimension of the restart $d=50$ and $60$, respectively, but is $6.00\%$ slower at $d=30$. The independent laptop benchmark gives a maximum reduction of the wall-clock time of $25.38\%$. In the field comparison under the matched settings, the maximum relative difference of the plasma field between ILU-GMRES and ILU-sGMRES is $0.194\%$.

Further tests cover $27$ combinations of the applied voltage, gas pressure and the driving frequency. Among them, $21$ sustain a discharge, including $17$ that satisfy the criterion of the periodicity within the prescribed simulation interval. Four discharges extinguish and two computations terminate when the reconstructed electron temperature reaches the prescribed upper limit. These tests establish the computational performance and the operating limitations of the selected combination of the discretization and the solver across the tested conditions.

\section*{Acknowledgments}
The authors declare no conflicts of interest. Zhenyu Zou and Haoran Guan contributed equally to this work as the co-first authors, while Kangxin Liu and Yufeng Wei serve as the co-corresponding authors. We gratefully acknowledge Professor Zhonghua Qiao from the Hong Kong Polytechnic University for his valuable support and assistance throughout this research.

\bibliography{references}

\end{document}